\documentclass[11pt,a4paper]{article}

\usepackage[utf8]{inputenc}
\usepackage[T1]{fontenc}
\usepackage{lmodern}
\usepackage[margin=1in]{geometry}
\usepackage{amsmath,amssymb,amsfonts,amsthm}
\usepackage{graphicx}
\usepackage{booktabs}
\usepackage{longtable}
\usepackage{multirow}
\usepackage{array}
\usepackage{tabularx}
\usepackage{float}
\usepackage{adjustbox}
\usepackage{tikz}
\usetikzlibrary{positioning,shapes.geometric}
\usepackage{bm}
\usepackage{bbm}
\usepackage{siunitx}
\usepackage{xcolor}
\usepackage{caption}
\usepackage{placeins}

\usepackage[authoryear,round]{natbib}

\usepackage{hyperref}
\hypersetup{
	colorlinks=true,
	linkcolor=blue,
	citecolor=blue,
	urlcolor=blue
}

\theoremstyle{plain}

\theoremstyle{definition}

\title{\bfseries Deep Learning and Conformal Prediction for Uncertainty-Aware Solar Irradiance Forecasting in Rural Microgrids in Limpopo Province}

\author{
	Ntanganedzeni Mandiwana, 
	Caston Sigauke,\thanks{Corresponding author: caston.sigauke@univen.ac.za; Tel.: +27-15-962-8135} 
	Thakhani Ravele, Jean Claude Ndogmo \\
	Department of Mathematical and Computational Sciences, \\University of Venda, Thohoyandou, 0950, Limpopo, South Africa 
}

\date{}

\begin{document}
	\maketitle
	
	\begin{abstract}
		\noindent Reliable forecasts of solar irradiance are necessary for decision-making on backup generation and battery storage in microgrids in Limpopo Province. However, a point forecast provides little information about forecast uncertainty. A spatio-temporal deep learning architecture that combines CNN-LSTM with Split Conformal Prediction (CP) and Adaptive Conformal Inference (ACI) was developed to predict 1-hour-ahead GHI at 12 rural locations. The hourly satellite data collected from NASA POWER between 2015 and 2024 were partitioned by time series into training (2015-2022), validation/calibration (2023), and test (2024). The tuned Convolutional Neural Network-Long Short-Term Memory(CNN–LSTM) achieved a daytime MAE of 21.39 W/m² and RMSE of 36.82 W/m², outperforming most benchmarks, although XGBoost achieved a slightly lower MAE of 21.08 W/m². Calibrating day and night regimes separately brought coverage in the forecast-defined day regime close to nominal: 0.9014 (Split CP) and 0.8980 (ACI) at the 90\% level and 0.9496 and 0.9489 at the 95\% level. These findings demonstrate the potential of empirically evaluated prediction intervals for uncertainty-aware solar forecasting while emphasising the need to assess coverage across operating regimes. 
	\end{abstract}
	
	\section{Introduction}\label{sec:1}
	\subsection{Overview}\label{sec:1.1}
	
	Solar photovoltaic (PV) systems are playing an increasing role in sustainable electricity generation due to decreasing PV technology costs, rising PV system efficiency, and climate policies \citep{sobri2018solar,singla2022comprehensive}. Solar generation is variable as surface irradiance varies with atmospheric conditions such as water vapour, aerosols and clouds. These variations in the atmosphere can cause sudden changes in irradiance and PV output on hourly timescales, affecting the balancing and energy management of power systems \citep{chaturvedi2016solar,gupta2021review}. Accurate irradiance forecasting is therefore important for integrating solar energy into modern energy systems \citep{bacher2009online,iheanetu2022solar}.
	
	The electricity system challenges are also pertinent to South Africa, where system constraints have heightened interest in the reliable integration of renewable generation. While Limpopo has significant solar potential, electricity connection data alone does not capture the reliability, affordability, or quality of service that individual rural communities enjoy. According to Statistics South Africa (StatsSA) 2024 GHS \citep{StatsSA2025GHS} for Limpopo, 96.6\% of households had access to mains electricity in 2024. This is a warning against defining the province as generally unelectrified and does not rule out the importance of decentralised systems for specific sites and applications. In islanded microgrids, generation and demand must be balanced locally, and the efficiency of battery use and the optimal selection of backup generation can be compromised by inaccurate predictions of generation and demand, leading to higher operating costs and potential supply shortfalls \citep{gaboitaolelwe2023machine,osifeko2025scenario}.
	
	The majority of forecasting techniques, ranging from statistical to deep learning models such as LSTM, CNN-LSTM, and Transformer-based networks, are aimed at providing point forecasts without uncertainty quantification \citep{chaturvedi2016solar,gupta2021review,singla2022comprehensive}. Without reliable uncertainty estimates, microgrid operators cannot assess risk and may adopt overly conservative strategies \citep{iheanetu2022solar,pandvzic2023advances}. Although conformal prediction (CP) provides prediction intervals with finite-sample marginal coverage guarantees under exchangeability and other common settings, its application to spatio-temporal deep learning for multi-location Global Horizontal Irradiance (GHI) forecasting in rural, data-scarce settings is under-explored \citep{Nam2025comparativeAO, Moradi2025EnhancedRE}.
	
	This study aims to develop and empirically evaluate an uncertainty-aware forecasting framework that combines spatio-temporal deep learning with conformal prediction to produce prediction intervals for one-hour-ahead GHI forecasts across rural locations in Limpopo Province. The potential relevance of these forecasts to rural microgrid applications is explored through an illustrative decision analysis rather than by simulating or evaluating an operating microgrid. Using ten years (2015--2024) of hourly NASA POWER data at twelve sites, the study addresses four questions: (i) how accurately a hybrid CNN--LSTM forecasts one-hour-ahead GHI; (ii) whether it is more accurate than statistical, machine learning, and standalone deep learning models; (iii) what empirical coverage and interval-width characteristics are obtained from split conformal prediction and Adaptive Conformal Inference (ACI); and (iv) how the resulting prediction intervals affect illustrative risk-informed generator-activation decisions.
	
	\subsection{Literature Review}
	\label{sec:1.2}
	
	\subsubsection{Solar Irradiance and Global Horizontal Irradiance}
	
	Global Horizontal Irradiance (GHI) is the total shortwave solar irradiance incident on a horizontal surface, comprising direct and diffuse components \citep{chaturvedi2016solar,iheanetu2022solar}. It is a widely used measure of the solar resource and an important input for PV yield assessment. However, GHI is not the irradiance incident on a tilted PV module; module-plane irradiance (also known as plane-of-array (POA) irradiance) also depends on module tilt, azimuth, and the transposition of direct and diffuse radiation. This distinction becomes important in converting a GHI forecast to PV power. On hourly and sub-hourly timescales, cloud cover is an important source of surface-irradiance variability, with water vapour and aerosols also influencing atmospheric transmission \citep{chaturvedi2016solar}. Satellite-derived and reanalysis data can also be used in areas where ground measurements are difficult to obtain. However, it is important to account for their uncertainty and local representativeness \citep{gaboitaolelwe2023machine}.
	
	\subsubsection{Deterministic and Machine Learning Forecasting Methods}
	
	Solar forecasting has evolved from simple statistical models to machine learning. The persistence model, which assumes that future irradiance equals the last observation, is widely used as a baseline model and performs reasonably well for short horizons under stable conditions \citep{chaturvedi2016solar}. Linear regression includes only explanatory variables and cannot capture nonlinear dynamics. Ensemble models such as random forests and XGBoost can model nonlinear relationships between meteorological variables and are more efficient than linear models and simple neural networks across various horizons \citep{yagli2019automatic,ledmaoui2023forecasting,vennila2022forecasting}. In addition, hybrid methods can be used to increase accuracy further, such as clear-sky baseline irradiance models and machine learning models for atmospheric deviations, as in \citep{gala2016hybrid}, and training a specialised model for various weather regimes, as in \citep{feng2018unsupervised}. However, all of these approaches provide only a single expected value, which is inadequate for risk-sensitive tasks, such as microgrid operation \citep{gupta2021review,singla2022comprehensive}.
	
	\subsubsection{Deep Learning approach for Solar Irradiance Forecasting}
	
	LSTM networks with gating mechanisms have been used to learn temporal dependencies and have shown lower forecasting errors than conventional machine learning approaches, including under changing weather conditions \citep{yu2019lstm}. CNNs can learn local patterns from regular inputs and are competitive in their own right as standalone models \citep{ghimire2019deep,azizi2023deep}, but they do not capture long-term temporal dependencies. Hybrid CNN--LSTM models have been developed by fusing CNN feature extraction with recurrent sequence modelling and have proven efficient in certain solar-forecasting scenarios \citep{ghimire2019deep}. Multi-location forecasting can use spatial convolutions to learn associations among geographically ordered locations that capture common atmospheric variability. This should not be confused with direct cloud-motion tracking: such tracking generally requires image sequences or explicit cloud-motion information, neither of which is supplied to the CNN--LSTM evaluated in this study. Instead, the model is trained on the statistical spatial associations between the irradiance and meteorological inputs. Such architectures still generate point forecasts, however, unless they are accompanied by an additional uncertainty quantification method \citep{iheanetu2022solar,pandvzic2023advances}.
	
	\subsubsection{Probabilistic Forecasting and Conformal Prediction}
	
	Probabilistic forecasting provides prediction intervals or complete predictive distributions, enabling decision-making to quantify uncertainty and manage risk \citep{pandvzic2023advances}. Although the interval properties are based on asymptotic arguments that may not hold for small samples, quantile regression estimates conditional quantiles \citep{pandvzic2023advances}. Bayesian approaches require prior specification and are computationally intensive \citep{iheanetu2022solar}, whereas ensemble methods typically require additional calibration \citep{mayer2022probabilistic}. These restrictions are especially restrictive in rural areas where access to data is limited, and computers are not readily available. Under exchangeability, conformal prediction is a model-agnostic approach for achieving distribution-free marginal coverage. Under the standard split conformal setting, it generates prediction sets that satisfy $P\left(Y_{n+1}\in C(X_{n+1})\right)\geq1-\alpha$ for exchangeable calibration and test examples, and a fixed prediction model, independent of the calibration data  \citep{angelopoulos2023conformal}. This qualification is relevant to time-series and spatial data, where exchangeability may be challenged by temporal and cross-location dependence. It has recently been applied to existing models with non-normal and heteroscedastic errors and has proven useful for renewable energy forecasting \citep{nthangeni2026enhancing,Moradi2025EnhancedRE,Nam2025comparativeAO}.
	
	\subsubsection{Spatio-Temporal Forecasting and Rural Microgrids}
	
	Correlated irradiance variations can occur between cloud systems at different locations, and this can be used directly in cloud models that are developed for a single location \citep{blanc2017short}. Cloud Motion Vector techniques derived from satellite imagery can be used to estimate cloud displacement between images, with typical time horizons of 30 minutes to 6 hours \citep{blanc2017short}. These image-based methods are distinct from multi-location time-series models, which learn statistical associations among observations at geographically distributed sites without explicitly tracking cloud motion. Spatial information can also be incorporated into deep learning models for multi-location forecasting, and irradiance fields can be reconstructed from a sparse number of observations using spatial interpolation and IoT sensor networks \citep{Santaf2025ATS}. Microgrids can provide rural electrification when grid expansion is not feasible \citep{gaboitaolelwe2023machine}. Forecast errors are critical in an islanded microgrid, as they could lead to load shedding, inefficient generator scheduling, increased fuel consumption, and accelerated battery degradation \citep{osifeko2025scenario}. Probabilistic forecasts have been utilised for risk-sensitive storage and backup decisions, while integrated forecasting and optimisation frameworks have enhanced microgrid operations \citep{Jain2025IntelligentEM, Negi2025IoTEnabledIS, Khan2026AIDrivenOO}.
	
	\subsubsection{Research Gap}
	\label{sec:1.2.6}
	
	This study is motivated by four gaps. First, most statistical, machine learning, and deep learning approaches produce point forecasts without a measure of uncertainty \citep{chaturvedi2016solar,gupta2021review,singla2022comprehensive}. Second, traditional probabilistic methods may lack finite-sample coverage properties or require strong assumptions and extensive computations \citep{iheanetu2022solar,pandvzic2023advances}. Third, solar forecasting research is concentrated in developed regions, with little attention to data-limited African settings and their climatic patterns \citep{gaboitaolelwe2023machine,pandvzic2023advances}. Fourth, conformal prediction is not well explored with spatio-temporal deep learning in the context of irradiance forecasting \citep{nthangeni2026enhancing, Nam2025comparativeAO, Moradi2025EnhancedRE}. As far as we know, no work has developed and empirically evaluated a spatio-temporal GHI forecasting framework using a CNN--LSTM and explicitly discussed its potential usefulness for rural microgrid applications across several sites in Limpopo Province.
	
	\subsection{Contribution of the study}
	\label{sec:1.3}
	
	The work constructs and validates a spatiotemporal CNN-LSTM forecasting approach that combines split conformal prediction and Adaptive Conformal Inference (ACI) to predict GHI values 1 hour in advance for 12 rural microgrid stations in Limpopo province, with uncertainty intervals. This research shows how such prediction intervals can be used to address uncertainty in the scheduling of generation and batteries.
	
	\subsection{ Research Highlights}
	The key research highlights of the study are:
	\begin{itemize} 
		\item Tuned CNN–LSTM had good point-forecast accuracy (daytime MAE 21.39 W/m² and RMSE 36.82 W/m²), which was better than most benchmarks (XGBoost had a slightly lower MAE of 21.08 W/m²).
		
		\item Calibrating day and night regimes separately brought coverage in the forecast-defined day regime close to nominal: 0.9014 (Split CP) and 0.8980 (ACI) at the 90\% level and 0.9496 and 0.9489 at the 95\% level.
		
		\item Regime-specific calibration improved daytime coverage. Separate day/night calibration brought coverage close to nominal in the forecast-defined day regime but at the cost of wider daytime intervals.
		
		\item ACI improved interval efficiency but not empirical coverage. ACI produced time-varying intervals with lower interval scores than Split CP, but its pooled and daytime coverage was about 0.5 percentage points above or below Split CP rather than better or worse.
		
		\item Interval-based scheduling reduced missed shortfalls. In the illustrative analysis, interval-based scheduling reduced missed shortfalls by 67.8\% with Split CP and 72.2\% with ACI (with relatively small increases in hourly generator activation decisions [2.3–2.6]). The study states that empirical coverage should be assessed across regimes, and the results are not a formal split-conformal finite-sample guarantee because calibration data were also used for model selection and observations are temporally/spatially dependent.
	\end{itemize}
	
	The remainder of the paper is organised as follows. Section~\ref{sec:2.0} describes the data and methods, Section~\ref{sec:3.0} presents the results, Section~\ref{sec:4.0} discusses them and the limitations of the study, and Section~\ref{sec:5.0} concludes.
	
	\section{Data and Methodology}
	\label{sec:2.0}
	
	The study comprises exploratory data analysis, data preprocessing and feature engineering, a hybrid CNN--LSTM point forecaster with Bayesian hyperparameter optimisation, a post hoc conformal prediction layer, and an evaluation that includes an illustrative microgrid decision analysis. Figure~\ref{fig:cnn_lstm_architecture} shows the architecture of the proposed CNN--LSTM with its conformal prediction layer.
	
	\subsection{Study Area and Data}
	\label{sec:2.1}
	
	Limpopo Province also has significant solar potential, with a wet summer season characterised by convective clouds that can lead to a pronounced drop in surface irradiance, and a relatively dry winter season with more stable clear-sky conditions. The percentage of households with mains electricity (96.6\%) reported for Limpopo in 2024 \citep{StatsSA2025GHS} is a province-level statistic and does not indicate the electricity connection status or the quality of the electricity supply at each location. The twelve rural locations were selected to provide geographic coverage and to examine spatial heterogeneity in GHI (Table~\ref{tab:sites}). They are not considered a validated sample of off-grid communities, and no estimate of electricity access deficits at the local household level is provided.
	
	\begin{table}[H]
		\caption{The rural study sites in Limpopo Province and their mean daytime GHI for the period (2015--2024).\label{tab:sites}}
		\begin{tabularx}{\textwidth}{lcccc}
			\toprule
			\textbf{Site} & \textbf{District} & \textbf{Latitude} & \textbf{Longitude} & \textbf{Mean Daytime GHI (W/m$^2$)}\\
			\midrule
			Polokwane   & Capricorn  & $-23.90$ & 29.45 & 443.98\\
			Groblersdal & Sekhukhune & $-25.19$ & 29.45 & 458.93\\
			Thabazimbi  & Waterberg  & $-24.59$ & 27.41 & 462.42\\
			Phalaborwa  & Mopani     & $-23.94$ & 31.14 & 410.92\\
			Musina      & Vhembe     & $-22.35$ & 30.04 & 434.99\\
			Tolwe       & Vhembe     & $-23.00$ & 28.56 & 452.98\\
			Giyani      & Vhembe     & $-23.30$ & 30.72 & 410.88\\
			Waterpoort  & Vhembe     & $-22.90$ & 29.63 & 449.33\\
			Lephalale   & Waterberg  & $-23.68$ & 27.74 & 462.88\\
			Modimolle   & Waterberg  & $-24.70$ & 28.70 & 453.76\\
			Hoedspruit  & Mopani     & $-24.35$ & 30.95 & 432.81\\
			Burgersfort & Sekhukhune & $-24.67$ & 29.73 & 457.37\\
			\bottomrule
		\end{tabularx}
		\noindent{\footnotesize{Note: Coordinates are in decimal degrees (WGS 84).}}
	\end{table}
	
	Hourly meteorological and solar irradiance data were obtained from the NASA Prediction of Worldwide Energy Resources (POWER) Hourly API for twelve locations in Limpopo Province, South Africa, covering the period from 1 January 2015 to 31 December 2024. NASA POWER combines satellite-derived surface radiation products for solar parameters with meteorological data from atmospheric modelling and data assimilation systems \citep{NASA_POWER_Methodology}. The Hourly API offers time-series data for selected solar and meteorological parameters, and can be used in either Coordinated Universal Time (UTC) or Local Solar Time (LST) conventions  \citep{NASA_POWER_Hourly_API}. The original data extraction used the API's default LST convention. All 12 sites are in the same 15$^\circ$ longitude belt, centred at 30$^\circ$E, which means that there is a consistent hourly time reference for all study sites. The hourly timestamps represent the beginning of each hourly interval \citep{NASA_POWER_Hourly_API}. The variables were GHI (the target, W/m$^2$), clear-sky GHI, air temperature, wind speed, relative humidity at 2~m, wind direction, and cloud cover. The solar irradiance variables are satellite-derived, while the meteorological variables are derived from atmospheric modelling and data-assimilation products; neither is a direct measurement at the study coordinates \citep{NASA_POWER_Methodology}. The solar variables (GHI, clear-sky GHI, and cloud cover) are provided on a $1^\circ\times1^\circ$ grid and the meteorological variables are provided by the Modern-Era Retrospective Analysis for Research and Applications, Version 2 (MERRA-2), on a $0.5^\circ\times0.625^\circ$ grid. Because sites in the same grid cell can receive identical values, candidate sites that shared a cell were replaced during site selection. The final sites were then verified by computing haversine distances for all 66 pairs, checking for shared cells under both grid specifications with two edge alignments, and directly comparing the daytime GHI series of each pair (share of identical values, maximum absolute difference, and Pearson correlation).
	
	\subsection{Exploratory Data Analysis}
	\label{sec:2.2}
	
	Seasonal differences in daytime GHI (summer: December--February; autumn: March--May; winter: June--August; spring: September--November) were tested with the Kruskal--Wallis test \citep{kruskal1952use} and Dunn's pairwise tests with Bonferroni correction \citep{dunn1964multiple}. A monotonic trend in annual mean daytime GHI was tested with the Mann--Kendall test \citep{mann1945nonparametric}, with Sen's slope as the trend magnitude \citep{sen1968estimates}. Temporal dependence was examined with the autocorrelation function of each site's series and with cross-correlations between GHI and each predictor at lags of $\pm24$~h. Because daytime GHI is skewed, associations between GHI and the predictors, and between sites, were measured with Kendall's $\tau$ \citep{kendall1938new}. Pairwise correlations were compared with haversine distance using a Mantel permutation test \citep{mantel1967detection} (9999 permutations) to test distance dependence, and the global Moran's $I$ \citep{moran1950notes} was calculated for site-level mean daytime GHI using row-standardised inverse-distance weights (9999 permutations).
	
	\subsection{Data Preprocessing and Feature Engineering}
	\label{sec:2.3}
	
	Data were screened for missing values, duplicate times, and chronological order. To ensure continuity of the hourly series, zero-GHI nighttime data were retained to capture changes around sunrise and sunset. Daytime GHI, temperature, wind speed, relative humidity, and cloud cover were screened for extremes with a Peaks-Over-Threshold (POT) procedure, fitting a Generalised Pareto Distribution (GPD) to exceedances above the 95th and below the 5th percentile within hour-of-day and month groups and flagging observations with a fitted survival probability below 0.01. This tail-based method was used instead of the Z-rule as daytime GHI is strongly skewed. The boundary values of 0\% and 100\% were not included in the cloud cover fit, as they represent clear and overcast extremes, respectively. Flagged values were retained because reanalysis values are not subject to instrument faults, and the effect of retaining them was examined in a sensitivity analysis in which XGBoost was retrained without the training samples whose target hour contained a flagged GHI value.
	
	The clear-sky index was calculated as $CSI_t=GHI_t/(GHI^{clear}_t+\epsilon)$ and saturated at 1 during the cloud-enhancement events. Clear-sky GHI was not used directly as an input to the model, but only as the denominator in the CSI; it is effectively a tautological predictor \citep{gala2016hybrid}. The hour of day, month, and wind direction were encoded as sine--cosine pairs. A 24-h look-back window was used to build the lags of the meteorological predictors, while lags of $k\in\{1,2,3,6,12,24,48\}$~h were built for GHI and the CSI; the meteorological predictors were not lagged because the cross-correlation analysis showed no consistent lag structure beyond a small lag of $-2$~h for temperature and relative humidity, which is already included in the 24-h look-back window. Three spatial features were added: the inverse-distance-weighted spatial lag of GHI (and, separately, of the CSI) from the other eleven sites.
	
	\begin{equation}
		\tilde{x}_{t,i}=\sum_{j\neq i}w_{ij}\,x_{t,j}, \qquad w_{ij}=\frac{1/d_{ij}}{\sum_{j\neq i}1/d_{ij}},
		\label{eq:spatial_lag}
	\end{equation}
	
	where $d_{ij}$ is the haversine distance; the spatial coefficient of variation across the twelve sites at each hour, $CV_t=\sigma_t/(\bar{x}_t+\epsilon)$; and the scaled latitude and longitude of each site.
	
	Variable selection used the Elastic Net \citep{zou2005regularization},
	
	\begin{equation}
		\hat{\boldsymbol{\beta}}=\arg\min_{\boldsymbol{\beta}}\left\{\frac{1}{2N}\sum_{t=1}^{N}\left(y_t-\mathbf{x}_t^{\top}\boldsymbol{\beta}\right)^2+\lambda\left[\rho\left\|\boldsymbol{\beta}\right\|_1+\frac{1-\rho}{2}\left\|\boldsymbol{\beta}\right\|_2^2\right]\right\},
		\label{eq:elasticnet}
	\end{equation}
	
	where $\lambda$ is the penalty strength and $\rho$ the mixing parameter. Both were selected by five-fold cross-validation on the training set over 100 logarithmically spaced penalties from $10^{-6}$ to 10 and $\rho\in \{0,0.1,0.3,0.5,0.7,0.9,0.95,0.99,1\}$ \citep{fundama2026forecasting}. GHI, temperature, wind speed, relative humidity, cloud cover, and the spatial lag of GHI were standardised with training-set statistics only; the GHI lags and spatial lag were standardised using the mean and standard deviation of GHI; the bounded features were not rescaled.
	
	Inputs were created using a sliding window of $T=24$~h, resulting in inputs  $\mathbf{X}^{(i)}\in\mathbb{R}^{T\times F\times L}$ where $F$ is the number of features and $L=12$ is the number of sites, and the target was GHI at all sites in the next hour, $\mathbf{y}^{(i)}\in\mathbb{R}^{L}$. Look-back windows of 24, 48, and 72~h were compared against a single-layer LSTM proxy, with 24~h used for all models. The sites were ordered along the location axis by a nearest-neighbour tour of their coordinates, so that adjacent positions are geographically close. The data were split chronologically (Table~\ref{tab:data_partition}): 2015--2022 for training, 2023 for validation (hyperparameter tuning, early stopping, training-run selection, and conformal calibration), and 2024 for testing. Therefore, the 2023 observations were also used for model selection and calibration, and this was taken into account when interpreting the empirical interval coverage.
	
	\begin{table}[H]
		\caption{Chronological partition of the data.\label{tab:data_partition}}
		\begin{tabularx}{\textwidth}{lcccc}
			\toprule
			\textbf{Subset} & \textbf{Period} & \textbf{Timestamps} & \textbf{Records} & \textbf{Forecast Samples}\\
			\midrule
			Training & 2015--2022 & 70,128 & 841,536 & 70,104\\
			Validation (calibration) & 2023 & 8760 & 105,120 & 8736\\
			Test & 2024 & 8784 & 105,408 & 8760\\
			\bottomrule
		\end{tabularx}
	\end{table}
	
	\subsection{Forecasting Models}
	\label{sec:2.4}
	
	\subsubsection{Benchmark Models}
	
	Six benchmark models were used to assess the proposed CNN--LSTM. All were evaluated on the same chronological partition and test period, and their configurations are given in Table~\ref{tab:configs}.
	
	\paragraph{Lag-1 Persistence Model}
	
	The persistence model assumes that GHI in the next hour equals the current observed value \citep{chaturvedi2016solar}:
	
	\begin{equation}
		\hat{\mathbf{y}}_{t+1}=\mathbf{y}_t,
		\label{eq:persistence}
	\end{equation}
	
	where $\hat{\mathbf{y}}_{t+1}\in\mathbb{R}^{L}$ is the forecast GHI at all $L=12$ sites and $\mathbf{y}_t$ is the observed GHI at time $t$. It is a common benchmark, however at hourly resolution, it is not doing well around dawn and dusk times as GHI changes fast.
	
	\paragraph{Seasonal Naive Model}
	
	The seasonal naive model forecasts GHI as the observation at the same hour on the previous day:
	
	\begin{equation}
		\hat{\mathbf{y}}_{t}=\mathbf{y}_{t-24}.
		\label{eq:seasonal_naive}
	\end{equation}
	
	Because it reproduces the diurnal cycle, it was used as the primary naive reference for the skill scores, with persistence retained as a secondary reference.
	
	\paragraph{Random Forest}
	
	Random Forest (RF) is an ensemble of $B$ regression trees, each trained on a bootstrap sample with a random subset of features considered at each split \citep{yagli2019automatic}. Its prediction is the average of the individual trees:
	
	\begin{equation}
		\hat{\mathbf{y}}=\frac{1}{B}\sum_{b=1}^{B}f_b(\mathbf{x}),
		\label{eq:random_forest}
	\end{equation}
	
	where $f_b(\mathbf{x})$ is the prediction of the $b$-th tree for input $\mathbf{x}$. An independent RF was fitted for each site on the flattened sliding-window features.
	
	\paragraph{Extreme Gradient Boosting (XGBoost)}
	
	In contrast, XGBoost constructs sequential decision trees that each are designed to minimize the error of the previous ensemble \citep{ledmaoui2023forecasting}. It minimises the regularised objective
	
	\begin{equation}
		\mathcal{L}=\sum_{i=1}^{N}\ell\left(y_i,\hat{y}_i^{(t)}\right)+\sum_{k=1}^{K}\Omega(f_k), \qquad \Omega(f_k)=\gamma T+\frac{1}{2}\lambda\|\mathbf{w}\|^2,
		\label{eq:xgboost}
	\end{equation}
	
	where $\ell$ is a differentiable loss, $\hat{y}_i^{(t)}$ is the prediction at boosting iteration $t$, $f_k$ is the $k$-th tree, and $\Omega$ penalises the number of leaves $T$ and the leaf weights $\mathbf{w}$. As with RF, an independent estimator was fitted for each site; the number of boosting rounds (85) was set by early stopping on the validation set.
	
	\paragraph{Standalone LSTM}
	The LSTM is a recurrent network whose gates selectively retain or discard information over time \citep{yu2019lstm}. At each time step $t$, it computes
	
	\begin{equation}
		\begin{aligned}
			\mathbf{f}_t&=\sigma\left(\mathbf{W}_f\mathbf{x}_t+\mathbf{U}_f\mathbf{h}_{t-1}+\mathbf{b}_f\right), &
			\mathbf{i}_t&=\sigma\left(\mathbf{W}_i\mathbf{x}_t+\mathbf{U}_i\mathbf{h}_{t-1}+\mathbf{b}_i\right),\\
			\mathbf{o}_t&=\sigma\left(\mathbf{W}_o\mathbf{x}_t+\mathbf{U}_o\mathbf{h}_{t-1}+\mathbf{b}_o\right), &
			\tilde{\mathbf{c}}_t&=\tanh\left(\mathbf{W}_c\mathbf{x}_t+\mathbf{U}_c\mathbf{h}_{t-1}+\mathbf{b}_c\right),\\
			\mathbf{c}_t&=\mathbf{f}_t\odot\mathbf{c}_{t-1}+\mathbf{i}_t\odot\tilde{\mathbf{c}}_t, &
			\mathbf{h}_t&=\mathbf{o}_t\odot\tanh(\mathbf{c}_t),
		\end{aligned}
		\label{eq:lstm}
	\end{equation}
	
	where $\mathbf{f}_t$, $\mathbf{i}_t$, and $\mathbf{o}_t$ are the forget, input, and output gates, $\mathbf{c}_t$ is the cell state, $\mathbf{h}_t$ is the hidden state, $\sigma$ is the sigmoid function, $\odot$ denotes element-wise multiplication, and $\mathbf{W}$, $\mathbf{U}$, and $\mathbf{b}$ are learned weights and biases. The standalone LSTM receives the features and locations flattened at each time step and outputs $\hat{\mathbf{y}}_{t+1}\in\mathbb{R}^{L}$.
	
	\paragraph{Standalone CNN}
	CNNs are used to learn local patterns from structured inputs \citep{azizi2023deep,ghimire2019deep}. For a filter $\mathbf{w}$ of size $k$, the one-dimensional convolution at position $p$ is
	
	\begin{equation}
		z_p=f\left(\sum_{j=0}^{k-1}w_j\,x_{p+j}+b\right),
		\label{eq:cnn}
	\end{equation}
	
	where $w_j$ are the kernel weights, $b$ is a bias, and $f(\cdot)$ is a nonlinear activation such as ReLU. The standalone CNN is composed of convolution along the time axis of the flattened input, global max pooling and a dense output layer. The standalone CNN is not an exact ablation of the spatial stage of the hybrid since the hybrid is convolving across the location axis.
	
	\subsubsection{Proposed CNN--LSTM with Conformal Prediction}
	\label{sec:cnnlstm-arch}
	
\begin{figure}[H]
		\centering
		\includegraphics[width=\textwidth,height=0.75\textheight,keepaspectratio]{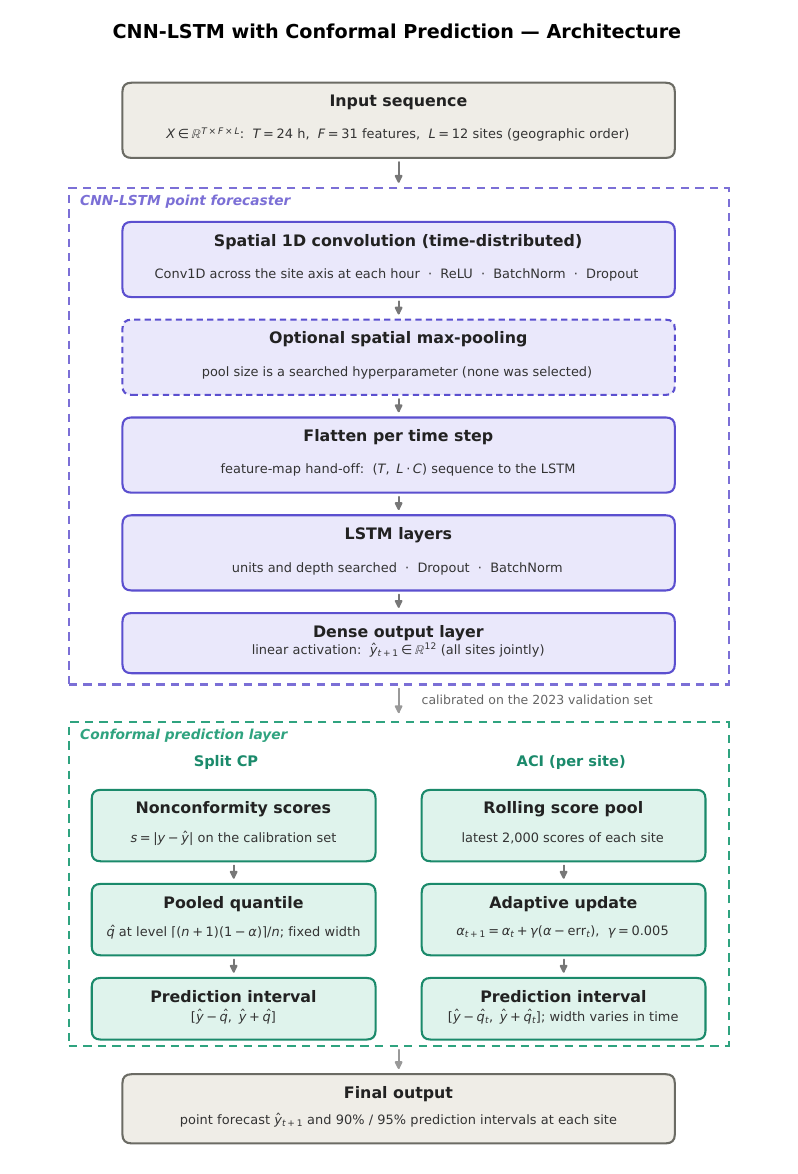}
		\caption{Architecture of the proposed CNN--LSTM with conformal prediction framework. The purple dashed area represents the CNN--LSTM point forecasting part, while the teal dashed area represents the post hoc conformal prediction layer.\label{fig:cnn_lstm_architecture}}
	\end{figure}

	The proposed model has two components: a hybrid CNN--LSTM that produces point forecasts for all twelve sites simultaneously, and a conformal prediction layer that wraps the trained model to produce prediction intervals (Figure~\ref{fig:cnn_lstm_architecture}). The CNN--LSTM processes the input in four stages \citep{ghimire2019deep}. In Stage~1, the input is permuted to $T\times L\times F$, and a time-distributed one-dimensional convolution is performed according the geographically ordered location axis at each time step,
	
	\begin{equation}
		z_{t,p}=\operatorname{ReLU}\left(\sum_{j=0}^{k-1}\mathbf{w}_j\cdot\mathbf{X}_{t,p+j}+b\right),
		\label{eq:cnnlstm_convolution}
	\end{equation}
	
	so that the filters act on neighbourhoods of nearby sites. The convolution thus discovers local statistical relationships on the ordered site dimension and is not based on cloud trajectories, satellite images, or explicit cloud-motion vectors. In Stage~2, optional max pooling is applied and the feature maps are flattened at each time step, giving a sequence of shape $T\times(L\cdot C)$ for $C$ filters. The temporal dependence in the 24-h window is modelled by stacked LSTM layers (Equation~(\ref{eq:lstm})) in stage~3. In Stage~4, a dense linear layer maps the final hidden state to the forecasts, $\hat{\mathbf{y}}_{t+1}=\mathbf{W}_{\mathrm{out}}\mathbf{h}_T+\mathbf{b}_{\mathrm{out}}\in\mathbb{R}^{L}$. The model was trained end-to-end by minimising the mean squared error across the twelve sites.
	
	\subsubsection{Training and Hyperparameter Optimisation}
	
	The deep learning models were trained with the Adam optimiser \citep{kingma2014adam} in mini-batches of 64, with early stopping on the validation loss, dropout, and batch normalisation after each convolutional layer and the final LSTM layer. Hyperparameter optimisation was restricted to the CNN-LSTM due to its computational cost. Bayesian optimisation \citep{snoek2012practical} (Keras Tuner, Gaussian-process surrogate) evaluated 40 trials, the first 10 of them random, each trained for up to 30 epochs (early-stopping patience 8), over the search space in Table~\ref{tab:configs}. Only one chronological train/validation split was performed for the search as it was impractical to repeat each trial with increasing window splits. The best configuration was retrained three times with different seeds (100--102) for up to 100 epochs (patience 15), and the run with the lowest validation loss was used for all subsequent analyses. The benchmarks and an untuned CNN--LSTM, which shares its settings with the standalone LSTM and CNN, used fixed configurations; a cross-validated grid search for Random Forest and XGBoost was attempted but was computationally infeasible.
	
	\begin{table}[H]
		\caption{Fixed configurations of the benchmark models and the CNN--LSTM search space. 
			\label{tab:configs}}
		\small
		\begin{tabularx}{\textwidth}{lX}
			\toprule
			\textbf{Model} & \textbf{Configuration}\\
			\midrule
			Random Forest & 50 trees; maximum depth 20; minimum leaf size 5; $\sqrt{T\times F\times L}$ features per split\\
			XGBoost & 85 rounds (early stopping, max.\ 150); depth 6; learning rate 0.1; row/column subsample 0.8/0.8; $L_1=0.1$, $L_2=1.0$\\
			Standalone LSTM & 2 $\times$ 128 units; dropout 0.3; learning rate $10^{-3}$\\
			Standalone CNN & 2 $\times$ 64 filters, kernel 3; global max pooling; dense 128; dropout 0.3; learning rate $10^{-3}$\\
			CNN--LSTM (untuned) & 2 $\times$ 64 filters, kernel 3, no pooling; 2 $\times$ 128 LSTM units; dropout 0.3; learning rate $10^{-3}$\\
			\midrule
			CNN--LSTM (search space) & Filters $\{32,64,128\}$; kernel $\{3,5,7\}$; CNN layers $\{1,2\}$; pooling $\{$none, 2, 3$\}$; LSTM layers $\{1,2,3\}$; LSTM units $\{64,128,256\}$; dropout $[0.1,0.5]$ (step 0.05); learning rate $[10^{-4},10^{-2}]$ (log scale)\\
			\bottomrule
		\end{tabularx}
		
		\noindent{\footnotesize{Note: The LSTM, CNN, and untuned CNN--LSTM used batch size 64, up to 50 epochs, early stopping (patience 15), and a learning rate halved after 7 epochs without improvement.}}
	\end{table}
	
	\subsection{Conformal Prediction}\label{sec:2.5}
	
	After training, two conformal methods were applied as post hoc procedures to quantify uncertainty in the point forecasts \citep{angelopoulos2023conformal}. In split conformal prediction (CP), the 2023 validation set was also used as the calibration set. Nonconformity scores were computed by site and forecast sample as $s_{i,l}=|y_l^{(i)}-\hat{y}_l^{(i)}|$ and aggregated across forecast samples and sites. Then the conformal quantile was calculated as in \citep{vovk2005algorithmic}
	
	\begin{equation}
		\hat{q}=\operatorname{Quantile}\left(\{s_{i,l}\},\ \frac{\lceil(n+1)(1-\alpha)\rceil}{n}\right),
		\label{eq:cp_quantile}
	\end{equation}
	
	where $n$ is the number of pooled nonconformity scores and $\alpha$ is the target miscoverage rate. The prediction interval at site $l$ was determined to be $[\hat{y}_l^{(i)}-\hat{q},\ \hat{y}_l^{(i)}+\hat{q}]$, with the lower bound restricted to zero.
	
	In the standard split-conformal setting (exchangeability between the calibration and test data, and a prediction model independent of the calibration data), this quantile construction is shown to guarantee a marginal coverage of at least $1-\alpha$ in the finite-sample case. However, this theoretical result needs to be qualified by the present experimental design. The observations from 2023 were used not only for conformal calibration but also for hyperparameter optimisation and early stopping, and for selecting the best CNN--LSTM training run based on validation loss. Thus, for the forecasting model, the same period was used to fit the model from which the calibration scores were subsequently obtained. Hence, the calibration scores are not completely independent of the model-selection procedure, and the standard split conformal finite-sample coverage guarantee is not completely valid for this experiment.
	
	In addition, the hourly observations are temporally dependent, and the twelve locations might be spatially dependent. Those, too, are factors that make the exchangeability assumption of the conventional split CP difficult to satisfy. Thus, the prediction intervals are viewed in this study as empirically evaluated uncertainty estimates, and their coverage is assessed in the subsequent test period of 2024, rather than as a demonstration of a formal finite-sample coverage guarantee.
	
	Because split CP produces a fixed interval width, Adaptive Conformal Inference (ACI) \citep{gibbs2021adaptive} was also implemented as an adaptive sequential procedure at each site. The working miscoverage rate is updated after each observation:
	
	\begin{equation}
		\alpha_{t+1}=\alpha_t+\gamma\left(\alpha_{\mathrm{target}}-err_t\right),
		\label{eq:aci}
	\end{equation}
	
	where $err_t=1$ if the observed GHI falls outside the prediction interval and $0$ otherwise. At each step, $\alpha_t$ determines the quantile of a rolling pool containing the 2000 most recent nonconformity scores, initialised using that site's calibration scores. The step size was set to $\gamma=0.005$.
	
	The ACI repeatedly adjusts the working miscoverage rate based on observed miscoverage over time, whereas the fixed-quantile split CP procedure does not. It is therefore investigated in terms of its empirical performance, particularly regarding variation in coverage and interval width during the test period. ACI alone does not eliminate the influence of temporal dependence or provide conditional coverage at the individual sites.
	
	Two additional variants were analysed. For the site-specific variant, the split CP quantile was estimated with each site's calibration scores. In the day/night-aware variant, an hour was assigned to the day regime when the forecast GHI exceeded 1~W/m$^2$, since observed GHI is not available at forecast time. Split CP then used a separate quantile for each regime, while ACI used a separate score pool and working miscoverage rate for each regime at each site. Prediction intervals at nominal confidence levels of 90\% and 95\% were formed.
	
	\subsection{Evaluation}
	\label{sec:2.6}
	
	Point forecasts were evaluated on the 2024 test set with the MAE, RMSE, MAPE, and sMAPE:
	
	\begin{equation}
		\begin{aligned}
			MAE&=\frac{1}{N}\sum_{i=1}^{N}|y_i-\hat{y}_i|, & RMSE&=\sqrt{\frac{1}{N}\sum_{i=1}^{N}(y_i-\hat{y}_i)^2},\\
			MAPE&=\frac{100}{N}\sum_{i=1}^{N}\left|\frac{y_i-\hat{y}_i}{y_i}\right|, & 
			sMAPE&=\frac{100}{N}\sum_{i=1}^{N}\frac{2|y_i-\hat{y}_i|}{|y_i|+|\hat{y}_i|}.
		\end{aligned}
		\label{eq:metrics}
	\end{equation}
	
	sMAPE was computed over all daytime hours ($y_i>0$), and MAPE only for $y_i>10$~W/m$^2$ to avoid instability near sunrise and sunset. Skill scores relative to the seasonal naive benchmark were computed for the MAE, RMSE, and MAPE as $SS=1-\text{metric}_{\text{model}}/\text{metric}_{\text{seasonal naive}}$.
	
	Intervals were evaluated by their coverage and normalised width,
	
	\begin{equation}
		PICP=\frac{1}{N}\sum_{i=1}^{N}\mathbf{1}\left(y_i\in[l_i,u_i]\right), \qquad PINAW=\frac{1}{NR}\sum_{i=1}^{N}(u_i-l_i),
		\label{eq:picp}
	\end{equation}
	
	where $R$ is the range of observed GHI in the test set, and by the Winkler interval score \citep{gneiting2007strictly},
	
	\begin{equation}
		IS_{\alpha}
		=
		(u-l)
		+\frac{2}{\alpha}(l-y)\,\mathbf{1}\{y<l\}
		+\frac{2}{\alpha}(y-u)\,\mathbf{1}\{y>u\}.
		\label{eq:is}
	\end{equation}
	
	Conformal prediction only provides an interval, so instead of using the interval score, the CRPS was approximated by treating it as a symmetric predictive representation, with midpoint $c_i$ and width $w_i$, $\widehat{CRPS}=N^{-1}\sum_i\left[|y_i-c_i|+w_i/2-w_i^2/(4\hat{q})\right]$, which is not a proper scoring rule. Because about half of all hours are night hours, in which GHI is zero and intervals are trivially covered, coverage was reported for all hours, daytime hours ($y>0$), and night hours for each site, in non-overlapping seven-day windows.
	
	Differences in accuracy were tested with the Diebold--Mariano (DM) test \citep{diebold1995comparing}. For the loss differential $d_t$ between two models, the statistic is $DM=\bar{d}/\sqrt{\widehat{\mathrm{Var}}(\bar{d})}$, testing $H_0:E(d_t)=0$ against $H_1:E(d_t)\neq0$, with a Newey--West variance estimator (Bartlett kernel, truncation lag 24~h). The loss was absolute or squared error, over all hours or daytime hours only (night hours were assigned a loss of 0 to maintain hourly alignment). A negative statistic indicates a lower loss for the first model. Tests were performed for each site with Holm-adjusted $p$-values \citep{holm1979simple}, and the number of sites is a consistency summary, as the sites are dependent.
	
	\subsection{Illustrative Microgrid Decision Analysis}\label{sec:2.7}
	
	Forecast GHI was converted to illustrative PV power as $P_{t+1}=\eta\cdot GHI_{t+1}\cdot A$, with an assumed efficiency $\eta=0.18$ and panel area $A=50$~m$^2$. At each hourly time step, the deterministic rule indicated generator activation when the point forecast of power fell below $P_{\mathrm{threshold}}=2000$~W; the interval-aware rules used the lower bound of the 90\% prediction interval. The activation hours reported for the generators are thus a count of activation decisions made by these rules for each hour, rather than a count of unique generator start events. The simulation did not represent generator on/off transitions, minimum run times, start-up delays, or other unit-commitment dynamics. Missed shortfall hours: hours when the actual power was below the threshold, but the governing quantity of the forecast (point forecast or interval lower bound) did not signal activation. A reserve margin proportional to the interval half-width, $\mathrm{Reserve}_{t+1}=\kappa\,w_{t+1}/2$ with $\kappa=0.5$, was calculated for battery storage on the GHI scale; this is constant under split CP, and changes over time under ACI. The analysis is illustrative and does not account for load profiles, battery degradation and fuel/tariff costs.
	
	\section{Results}\label{sec:3.0}
	
	\subsection{Exploratory Data Analysis}\label{sec:3.1}
	
	The dataset had no missing values, no duplicate timestamp--location records, and no gaps in the hourly series (87,672 timestamps per site). Pairwise site distances ranged from 49.5 to 384.9 km. No pair of sites shared a cell of the $0.5^\circ\times0.625^\circ$ grid, whereas two pairs (Groblersdal--Modimolle and Phalaborwa--Hoedspruit) shared a cell of the $1^\circ\times1^\circ$ grid under at least one alignment; for the ten closest pairs, at most 0.10\% of daytime hourly values were identical. The POT--GPD procedure flagged between 0.114\% (wind speed) and 0.477\% (cloud cover) of the 545,725 daytime records. All flagged values were retained: removing the flagged GHI targets from the XGBoost training set changed the daytime MAE by only $+0.21\%$.
	
\begin{figure}[H]
		\centering
		\includegraphics[width=\textwidth,height=1.0\textheight,keepaspectratio]{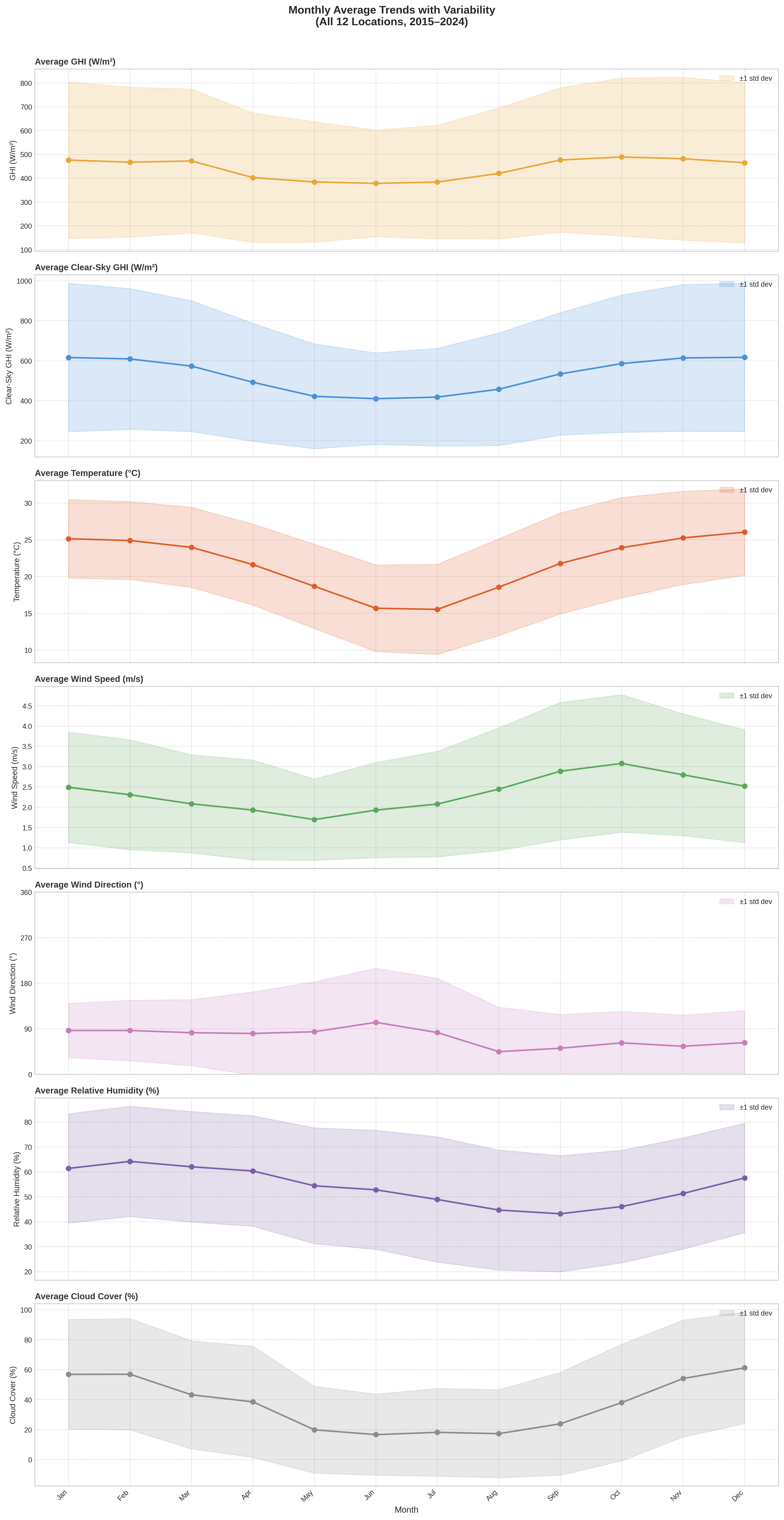}
		\caption{Monthly averages ($\pm1$ standard deviation) of GHI and meteorological variables across the twelve locations, 2015--2024.\label{fig:monthly_trends}}
	\end{figure}

	Table~\ref{tab:descriptive_stats} summarises the variables. Mean GHI was 230.44~W/m$^2$ over all hours and 444.25~W/m$^2$ over daytime hours, the difference reflecting zero irradiance at night. Spring had the highest mean daytime GHI (482.94~W/m$^2$) and winter the lowest (395.23~W/m$^2$) (Figure~\ref{fig:monthly_trends}); the seasonal differences were significant (Kruskal--Wallis $H=5803.83$, $p<0.001$; all six pairs significant by Dunn's test), and a Mann--Kendall test found no monotonic trend in annual mean daytime GHI over 2015--2024 ($p=0.2831$).
	
	\begin{table}[H]
		\caption{Descriptive statistics for GHI and meteorological variables (from 2015 to 2024, 12 sites).}
		\label{tab:descriptive_stats}
		\begin{tabularx}{\textwidth}{lcccc}
			\toprule
			\textbf{Variable} & \textbf{Mean} & \textbf{SD} & \textbf{Minimum} & \textbf{Maximum}\\
			\midrule
			\multicolumn{5}{l}{\textit{All observations ($n=1{,}052{,}064$)}}\\
			GHI (W/m$^2$)            & 230.440 & 310.589 & 0.000    & 1170.430\\
			Clear-sky GHI (W/m$^2$)  & 277.460 & 357.563 & 0.000    & 1170.970\\
			Temperature ($^\circ$C)  &  21.743 &   7.022 & $-2.960$ &   46.190\\
			Wind speed (m/s)         &   2.354 &   1.442 & 0.000    &   11.270\\
			Relative humidity (\%)   &  53.883 &  23.946 & 2.110    &  100.000\\
			Cloud cover (\%)         &  36.998 &  38.311 & 0.000    &  100.000\\
			\midrule
			\multicolumn{5}{l}{\textit{Daytime observations ($n=545{,}725$)}}\\
			GHI (W/m$^2$)            & 444.249 & 301.637 & 0.730    & 1170.430\\
			Clear-sky GHI (W/m$^2$)  & 534.895 & 329.811 & 2.220    & 1170.970\\
			Temperature ($^\circ$C)  &  25.332 &   6.483 & $-1.330$ &   46.190\\
			Wind speed (m/s)         &   2.748 &   1.495 & 0.000    &   11.270\\
			Relative humidity (\%)   &  43.694 &  21.356 & 2.110    &  100.000\\
			Cloud cover (\%)         &  40.338 &  38.216 & 0.000    &  100.000\\
			\bottomrule
		\end{tabularx}
	\end{table}
	
	GHI was strongly persistent: the mean autocorrelation across sites was 0.943 at lag 1, 0.580 at lag 3, $-0.550$ at lag 12, and 0.942 at lag 24. Among the predictors, clear-sky GHI had the strongest rank correlation with daytime GHI (Kendall's $\tau=0.781$), followed by temperature (0.389), while relative humidity ($-0.349$) and cloud cover ($-0.171$) were negatively associated. Temperature and relative humidity reached their peak cross-correlation with GHI at a lag of $-2$ h at every site (mean values of 0.760 and $-0.660$), that is, they followed GHI.
	
\begin{figure}[H]
		\centering
		\includegraphics[width=1.0\textwidth]{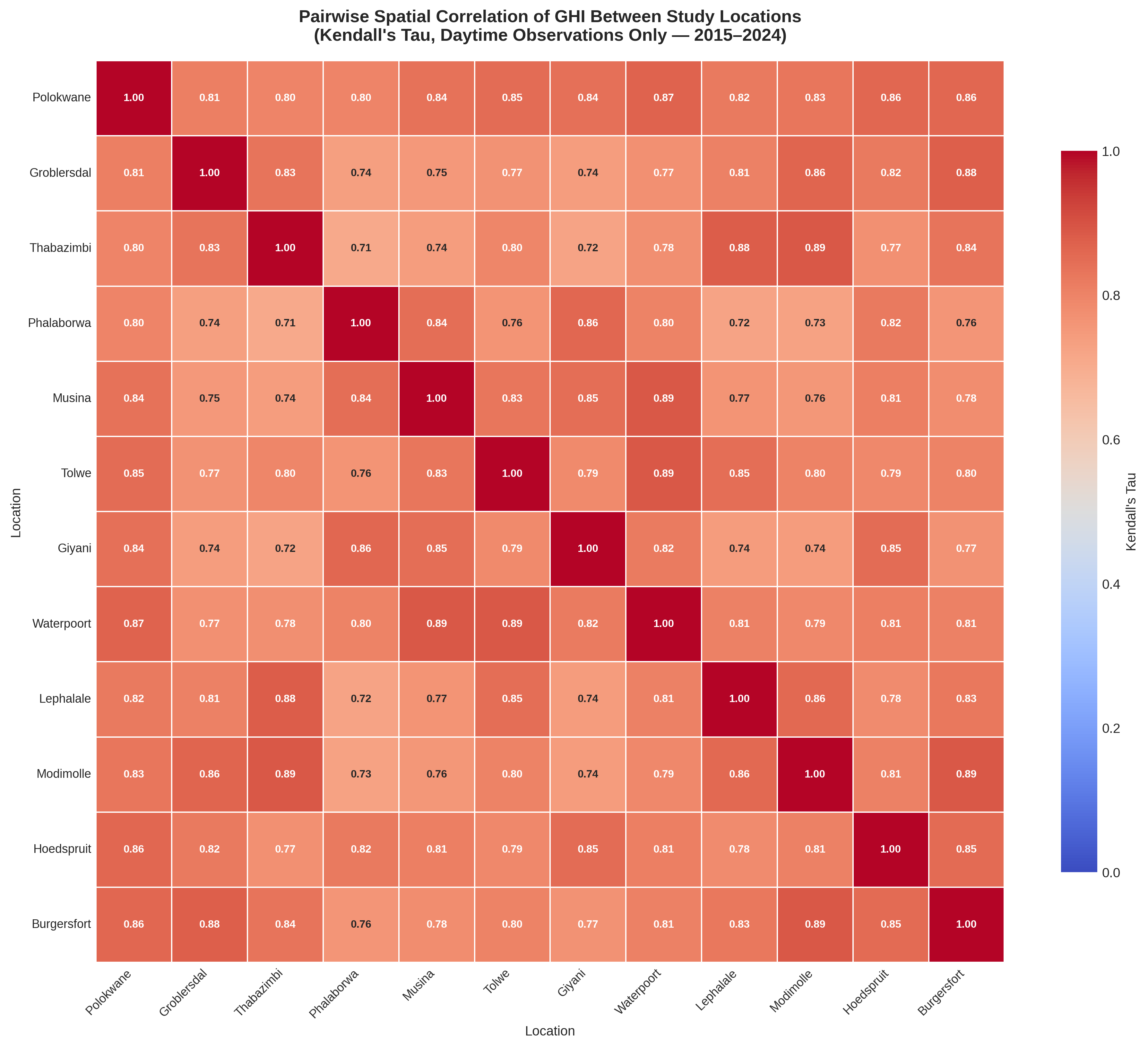}
		\caption{Pairwise Kendall correlation matrix of daytime GHI at the twelve study sites.}
		\label{fig:spatial_corr_heatmap}
	\end{figure}

	Daytime GHI was strongly related across sites (Figure~\ref{fig:spatial_corr_heatmap}). Pairwise Kendall's $\tau$ ranged from 0.7082 (Thabazimbi--Phalaborwa) to 0.8906 (Thabazimbi--Modimolle), with a mean of 0.8079, and was highest in winter (mean 0.8440) and lowest in summer (0.7858). Lead--lag cross-correlations between sites peaked at lag zero for every pair. Correlation decreased as distance increased (Mantel statistic $-0.654$, $p=0.0001$), and there was significant positive spatial autocorrelation in the site-level mean daytime GHI (Moran's $I=0.1565$, $p=0.0003$). Mean daytime GHI decreased from west to east (Kendall's $\tau$ with longitude $-0.657$, $p=0.003$), from 462.88~W/m$^2$ at Lephalale to 410.88~W/m$^2$ at Giyani, but was not significantly related to latitude ($p=0.250$).
	
\begin{figure}[H]
		\centering
		\includegraphics[width=0.8\textwidth]
		{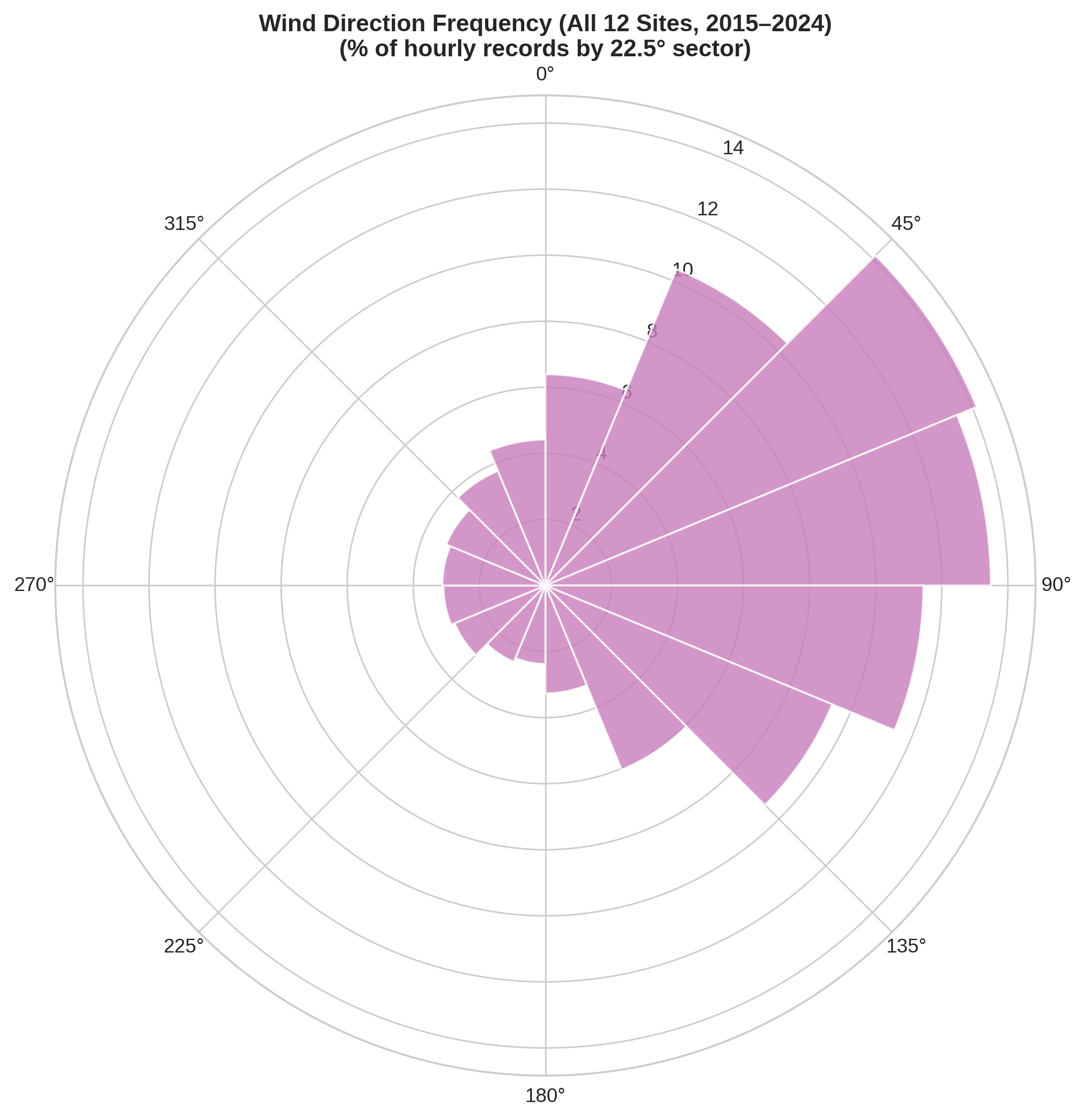}
		\caption{Frequency of hourly wind direction across the twelve locations, 2015--2024, in $22.5^{\circ}$ sectors (percentage of records).}
		\label{fig:wind_rose}
	\end{figure}

	Since wind direction is a circular variable, it was summarised with the frequency rose (Figure~\ref{fig:wind_rose}) as opposed to a mean and standard deviation. The most frequent wind directions were between  $45^{\circ}$ and $90^{\circ}$, with the two widest, $22.5^{\circ}$ each, contributing about 13--14\% of hourly records, and the least frequent were south-westerly to north-westerly.
	
	\subsection{Variable Selection and Model Configuration}
	\label{sec:3.2}
	
	The Elastic Net retained all 31 candidate features (selected $\rho=1.0$, $\lambda\approx2\times10^{-6}$; $R^2=0.984$). The largest coefficients were those for current GHI (1.2008), GHI at lag 1 (-0.4663), the spatial lag of GHI (0.1903), and the spatial lag of CSI (0.1839). We compared 24-, 48-, and 72-h look-back windows with a single-layer LSTM proxy and found validation losses of 0.00908, 0.00905, and 0.00883, respectively, and therefore chose the 24-h window for all models to ensure consistency in the comparison.
	
	The Bayesian search (40 trials, 14.22 h) selected trial 39 as the best configuration (proxy-validation loss of 0.00718). Following the trial-level configuration table, this trial included a single convolutional layer with 32 filters and a kernel size of 7, no pooling layers, 1 LSTM layer with 256 units, a 0.1 dropout rate, and a learning rate of $10^{-4}$ (667,596 trainable parameters). The dropout and learning rates were at the lower limits of their ranges. Across the three seeded training runs, the daytime MAE was 21.2699~$\pm$~0.1376~W/m$^2$ (coefficient of variation 0.65\%); the run with the lowest validation loss (daytime MAE 21.3946~W/m$^2$) was used for all subsequent analyses.
	
	\subsection{Deterministic Forecasting Results}\label{sec:3.3}
	
	\begin{table}[H]
		\centering
		\caption{Pooled daytime forecast errors and skill scores relative to the seasonal naive benchmark (2024 test set).\label{tab:deterministic}}
		\footnotesize
		\setlength{\tabcolsep}{3pt}
		\renewcommand{\arraystretch}{1.12}
		\begin{tabularx}{\textwidth}{@{}l*{7}{>{\centering\arraybackslash}X}@{}}
			\toprule
			\textbf{Model} &
			\textbf{MAE}\newline\textbf{(W/m\(^2\))} &
			\textbf{RMSE}\newline\textbf{(W/m\(^2\))} &
			\textbf{MAPE}\newline\textbf{(\%)} &
			\textbf{sMAPE}\newline\textbf{(\%)} &
			\textbf{SS}\newline\textbf{(MAE)} &
			\textbf{SS}\newline\textbf{(RMSE)} &
			\textbf{SS}\newline\textbf{(MAPE)} \\
			\midrule
			Persistence (lag 1)     & 127.21 & 145.71 & 77.67 & 63.26 & $-0.616$ & $-0.055$ & $-2.091$ \\
			Seasonal naive (lag 24) &  78.70 & 138.10 & 25.13 & 21.59 & --       & --       & --       \\
			Random Forest           &  32.18 &  54.25 & 11.28 &  9.98 & 0.591    & 0.607    & 0.551    \\
			XGBoost                 & \textbf{21.08} & \textbf{36.63} & \textbf{7.57} & \textbf{7.70} & \textbf{0.732} & \textbf{0.735} & \textbf{0.699} \\
			Standalone LSTM         &  23.97 &  40.37 &  8.68 &  9.81 & 0.696    & 0.708    & 0.655    \\
			Standalone CNN          &  60.69 &  82.00 & 18.11 & 18.45 & 0.229    & 0.406    & 0.279    \\
			CNN--LSTM (untuned)     &  23.26 &  38.67 &  8.80 & 11.04 & 0.705    & 0.720    & 0.650    \\
			CNN--LSTM (tuned)       &  21.39 &  36.82 &  7.88 &  9.66 & 0.728    & 0.733    & 0.687    \\
			\bottomrule
		\end{tabularx}
		\par\smallskip
		\noindent{\footnotesize Note: MAPE computed for observed GHI $>10$~W/m$^2$ (52,458 forecasts). Best values in bold.}
	\end{table}
	
	Table~\ref{tab:site_level_mae} gives a more detailed representation of the forecasting performance for the twelve sites in the study. XGBoost achieved the lowest MAE at eight locations, while the tuned CNN--LSTM achieved the lowest MAE at the remaining four locations. This indicates that the relative performance of the two models varied across locations, despite their similar pooled daytime MAE values. Among all the models, the XGBoost achieved the lowest MAE value of 21.0807 W/m$^2$, and the tuned CNN--LSTM had the next lowest value of 21.3946 W/m$^2$. The tuned CNN--LSTM nevertheless consistently outperformed the standalone LSTM and untuned CNN--LSTM across all twelve locations. Overall, these results demonstrate competitive forecasting performance by the tuned CNN--LSTM, while also highlighting XGBoost's slightly stronger pooled point-forecast accuracy.
	
	\begin{table}[H]
		\centering
		\caption{Site-level daytime mean absolute error (MAE) of the forecasting models across the twelve study locations (W/m$^2$).}
		\label{tab:site_level_mae}
		\resizebox{\textwidth}{!}{%
			\begin{tabular}{lrrrrrrrr}
				\toprule
				\textbf{Location}
				& \textbf{Persistence}
				& \textbf{Seasonal Naive}
				& \textbf{RF}
				& \textbf{XGBoost}
				& \textbf{LSTM}
				& \textbf{CNN}
				& \textbf{CNN--LSTM (Untuned)}
				& \textbf{CNN--LSTM (Tuned)} \\
				\midrule
				Burgersfort & 131.08 & 67.41 & 28.75 & 20.19 & 20.92 & 56.57 & 21.79 & \textbf{19.54} \\
				Giyani      & 118.10 & 102.82 & 31.62 & \textbf{21.38} & 24.15 & 58.40 & 24.04 & 21.50 \\
				Groblersdal & 131.17 & 69.22 & 34.65 & 22.21 & 24.33 & 64.54 & 23.71 & \textbf{22.06} \\
				Hoedspruit  & 123.67 & 83.81 & 32.26 & 20.33 & 24.47 & 57.69 & 22.03 & \textbf{20.23} \\
				Lephalale   & 132.08 & 73.57 & 32.17 & \textbf{20.26} & 24.03 & 64.64 & 23.23 & 21.37 \\
				Modimolle   & 130.88 & 73.92 & 31.03 & 21.94 & 23.69 & 57.12 & 23.62 & \textbf{21.08} \\
				Musina      & 124.23 & 81.35 & 33.06 & \textbf{20.97} & 25.69 & 62.47 & 23.70 & 21.90 \\
				Phalaborwa  & 117.17 & 95.68 & 37.09 & \textbf{22.49} & 26.89 & 64.24 & 24.55 & 22.95 \\
				Polokwane   & 127.95 & 75.21 & 28.81 & \textbf{20.12} & 23.56 & 52.27 & 22.23 & 20.69 \\
				Thabazimbi  & 132.05 & 70.67 & 32.23 & \textbf{21.03} & 23.06 & 59.68 & 23.73 & 21.72 \\
				Tolwe       & 130.20 & 77.71 & 33.45 & \textbf{21.18} & 23.78 & 68.23 & 23.45 & 22.10 \\
				Waterpoort  & 128.03 & 72.94 & 31.04 & \textbf{20.86} & 23.01 & 62.43 & 23.00 & 21.59 \\
				\midrule
				\textbf{Pooled MAE}
				& 127.2135 & 78.7011 & 32.1791 & \textbf{21.0807}
				& 23.9666 & 60.6897 & 23.2579 & 21.3946 \\
				\bottomrule
			\end{tabular}%
		}
		\begin{flushleft}
			\footnotesize
			\textit{Note:} MAE values are reported in W/m$^2$. RF denotes Random Forest. The pooled MAE is calculated over the pooled daytime test observations and is not necessarily the arithmetic mean of the twelve site-level MAE values. Bold values indicate the lowest MAE for each location and for the pooled results.
		\end{flushleft}
	\end{table}
	
	XGBoost had the lowest pooled daytime error on every metric (Table~\ref{tab:deterministic}). The tuned CNN--LSTM was close behind, with an MAE 1.5\% and an RMSE 0.5\% higher than those of XGBoost. Tuning reduced the CNN--LSTM's MAE by 8.0\% (from 23.26 to 21.39~W/m$^2$), and the tuned model's MAE was 10.7\% lower than that of the standalone LSTM. The standalone CNN was the weakest trained model, and both naive benchmarks were far less accurate than all trained models. Phalaborwa had the highest MAE for five of the six trained models.
	
\begin{figure}[H]
		\centering
		\includegraphics[width=0.8\textwidth]{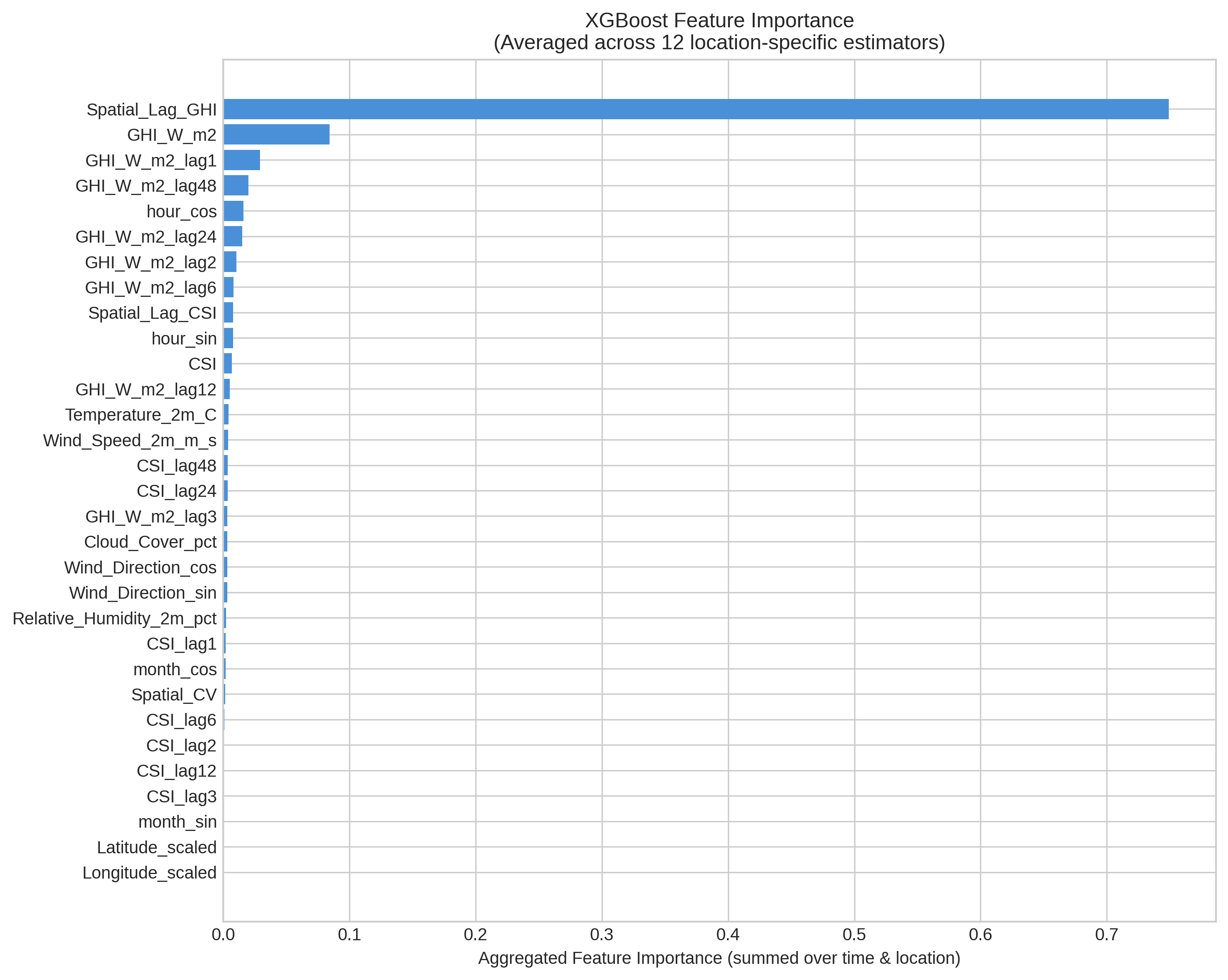}
		\caption{Feature importance of the XGBoost model, averaged over its twelve per-site estimators and summed over the 24 time steps and twelve locations of the input window.\label{fig:xgboost_importance}}
	\end{figure}

	The XGBoost feature importance was dominated by the spatial lag of GHI (0.7489), followed by current GHI (0.0843); together they accounted for 0.8333 of the total (Figure~\ref{fig:xgboost_importance}). The CSI and its spatial lag had importances below 0.01.
	
	Table~\ref{tab:dm} summarises the DM tests. The tuned CNN--LSTM had significantly lower loss than persistence, the seasonal naive model, Random Forest, and the standalone CNN and LSTM at all twelve sites, before and after Holm adjustment. Against XGBoost, the tuned CNN--LSTM was significantly better at two sites (Burgersfort and Modimolle) and XGBoost at four (Lephalale, Musina, Tolwe, and Waterpoort); after adjustment, only Lephalale ($p=0.0331$) and Tolwe ($p=0.0368$) remained significant, both in favour of XGBoost. With squared error loss, no difference between two models was remained significant after adjustment.
	
	\begin{table}[H]
		\caption{Diebold--Mariano tests across the twelve sites (daytime absolute error; 5\% level). Entries are the number of sites where Model A is better / Model B is better / no significant difference.\label{tab:dm}}
		\begin{tabularx}{\textwidth}{lcc}
			\toprule
			\textbf{Model A vs.\ Model B} & \textbf{Raw $p$-Values} & \textbf{Holm-Adjusted}\\
			\midrule
			Tuned CNN--LSTM vs.\ Persistence      & 12 / 0 / 0 & 12 / 0 / 0\\
			Tuned CNN--LSTM vs.\ Seasonal naive   & 12 / 0 / 0 & 12 / 0 / 0\\
			Tuned CNN--LSTM vs.\ Random Forest    & 12 / 0 / 0 & 12 / 0 / 0\\
			Tuned CNN--LSTM vs.\ Standalone CNN   & 12 / 0 / 0 & 12 / 0 / 0\\
			Tuned CNN--LSTM vs.\ Standalone LSTM  & 12 / 0 / 0 & 12 / 0 / 0\\
			Tuned CNN--LSTM vs.\ XGBoost          &  2 / 4 / 6 &  0 / 2 / 10\\
			\bottomrule
		\end{tabularx}
	\end{table}
	
	\subsection{Probabilistic Forecasting Results}\label{sec:3.4}
	
	The calibration set comprised 104,832 nonconformity scores (mean 11.21~W/m$^2$), while the mean of the test scores was 11.22~W/m$^2$. The Split CP quantiles were 32.47~W/m$^2$ at the 90\% level and 54.64~W/m$^2$ at the 95\% level. The performance of both methods on the 2024 test set was close to the nominal empirical pooled coverage (Table~\ref{tab:cp}). Split CP had slightly higher empirical coverage at both levels, whereas ACI had a lower interval score at both levels, by 8.2\% at 90\% and 10.8\% at 95\%. The CRPS approximations of the two methods differed by less than 1.0~W/m$^2$. A close match between the calibration and test score means is descriptive only and not exchangeable or guarantee of the standard split conformal, especially that 2023 observations were used for model selection.
	
	\begin{table}[H]
		\caption{Split CP and ACI on the 2024 test set (all hours).\label{tab:cp}}
		\begin{tabularx}{\textwidth}{llcc}
			\toprule
			\textbf{Level} & \textbf{Metric} & \textbf{Split CP} & \textbf{ACI}\\
			\midrule
			\multirow{5}{*}{90\%} & PICP                         & 0.9006 & 0.8989\\
			& PINAW                        & 0.0424 & 0.0448\\
			& Mean width (W/m$^2$)         & 48.45  & 51.21\\
			& CRPS approximation (W/m$^2$) & 23.47  & 23.86\\
			& Interval score (W/m$^2$)     & 119.57 & 109.73\\
			\midrule
			\multirow{5}{*}{95\%} & PICP                         & 0.9501 & 0.9494\\
			& PINAW                        & 0.0708 & 0.0691\\
			& Mean width (W/m$^2$)         & 80.82  & 78.96\\
			& CRPS approximation (W/m$^2$) & 32.43  & 31.44\\
			& Interval score (W/m$^2$)     & 160.01 & 142.67\\
			\bottomrule
		\end{tabularx}
	\end{table}
	
	Pooled coverage hid a large difference between day and night (Table~\ref{tab:daytime_coverage}). Night hours (48.1\% of test forecasts) have zero GHI and were always covered, whereas daytime coverage at the 90\% level was only 0.8084 for Split CP and 0.8050 for ACI. Coverage also varied by site (Split CP all-hour PICP at 90\%: 0.8886 at Phalaborwa to 0.9142 at Burgersfort) and over time: in non-overlapping seven-day windows, 46.2--55.8\% of windows per site were below 90\% coverage. When the quantile was estimated separately for each site, the all hour range was reduced to 0.8962 -- 0.9076, but daytime coverage was maintained at 0.7996 -- 0.8215.
	
	\begin{table}[H]
		\caption{Coverage (PICP) and mean interval width for all, daytime (observed GHI $>0$), and night hours.\label{tab:daytime_coverage}}
		\small
		\begin{tabularx}{\textwidth}{llcccccc}
			\toprule
			& & \multicolumn{3}{c}{\textbf{PICP}} & \multicolumn{3}{c}{\textbf{Mean Width (W/m$^2$)}}\\
			\cmidrule(lr){3-5}\cmidrule(lr){6-8}
			\textbf{Level} & \textbf{Method} & \textbf{All} & \textbf{Day} & \textbf{Night} & \textbf{All} & \textbf{Day} & \textbf{Night}\\
			\midrule
			90\% & Split CP & 0.9006 & 0.8084 & 1.0000 & 48.45 &  63.05 & 32.72\\
			90\% & ACI      & 0.8989 & 0.8050 & 1.0000 & 51.21 &  67.80 & 33.33\\
			95\% & Split CP & 0.9501 & 0.9038 & 1.0000 & 80.82 & 104.87 & 54.89\\
			95\% & ACI      & 0.9494 & 0.9024 & 1.0000 & 78.96 & 104.34 & 51.61\\
			\bottomrule
		\end{tabularx}
	\end{table}
	
	Calibrating day and night regimes separately brought coverage in the forecast-defined day regime close to nominal: 0.9014 (Split CP) and 0.8980 (ACI) at the 90\% level, and 0.9496 and 0.9489 at the 95\% level (Table~\ref{tab:daynight}). The price was wider dayregime intervals (mean width about 93--95~W/m$^2$ at 90\%, compared with 63--68~W/m$^2$ over daylight hours with pooled calibration). The day regime had a duration of 55.8\% of the test hours, whereas with GHI observed above 0, the duration was 51.9\%.
	
	\begin{table}[H]
		\caption{Day/night-aware Split CP and ACI (day regime: forecast GHI $>1$~W/m$^2$).\label{tab:daynight}}
		\small
		\begin{tabularx}{\textwidth}{llccccc}
			\toprule
			& & \multicolumn{3}{c}{\textbf{PICP}} & \multicolumn{2}{c}{\textbf{Mean Width (W/m$^2$)}}\\
			\cmidrule(lr){3-5}\cmidrule(lr){6-7}
			\textbf{Level} & \textbf{Method} & \textbf{All} & \textbf{Day Regime} & \textbf{Night Regime} & \textbf{Day Regime} & \textbf{Night Regime}\\
			\midrule
			90\% & Split CP & 0.9034 & 0.9014 & 0.9059 &  94.98 & 0.20\\
			90\% & ACI      & 0.9071 & 0.8980 & 0.9186 &  92.60 & 0.18\\
			95\% & Split CP & 0.9521 & 0.9496 & 0.9553 & 139.34 & 0.60\\
			95\% & ACI      & 0.9495 & 0.9489 & 0.9502 & 131.56 & 0.41\\
			\bottomrule
		\end{tabularx}
	\end{table}
	
\begin{figure}[H]
		\centering
		\includegraphics[width=\textwidth]{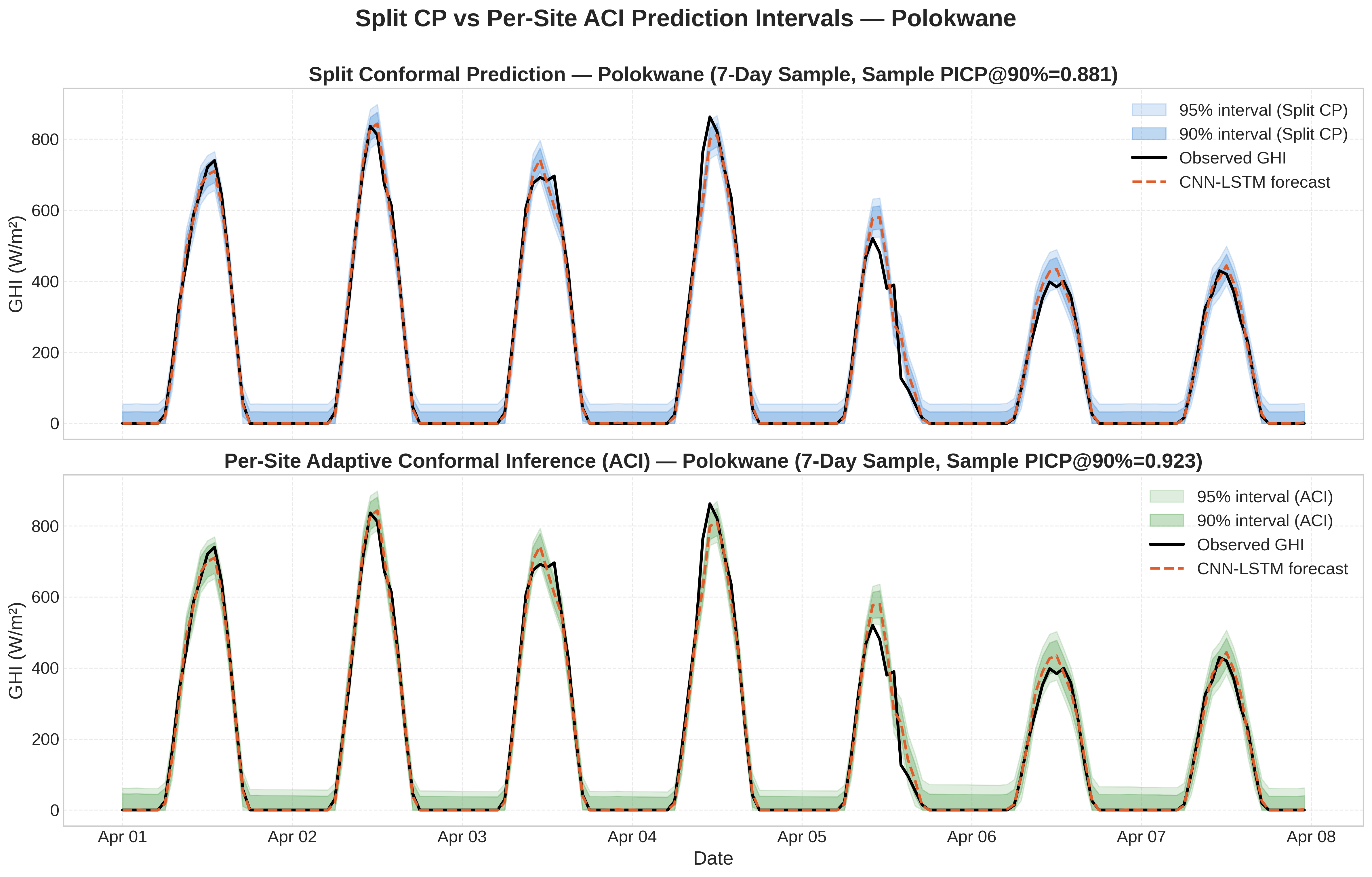}
		\caption{Split CP and ACI prediction intervals (90\% and 95\%) for Polokwane, 1--7 April 2024.\label{fig:cp_aci_polokwane}}
	\end{figure}

	Split CP intervals have a constant width, whereas ACI widths vary over time. In the Polokwane week shown in Figure~\ref{fig:cp_aci_polokwane}, the Split CP width at the 90\% level was 64.94~W/m$^2$ before truncation at zero, while the ACI width ranged from 36.50 to 91.07~W/m$^2$ (mean 59.18~W/m$^2$).
	
	\subsection{Illustrative Microgrid Decision Analysis}\label{sec:3.5}
	
	Using interval-based scheduling, the number of generator decisions per hour increased, while the number of missed shortfalls decreased significantly (Table~\ref{tab:microgrid}). Relative to the deterministic rule, Split CP produced 1,542 additional generator activation hours (2.3\%) and avoided 341 missed shortfall-hours (67.8\%); ACI produced 1,740 additional generator activation hours (2.6\%) and avoided 363 missed shortfall-hours (72.2\%). The Split CP battery reserve was effectively constant (16.24~W/m$^2$ implied by the quantile), whereas the ACI reserve varied by hour and site from 2.3 to 100.6~W/m$^2$. Raising the Split CP level from 90\% to 95\% increased daytime coverage from 0.8084 to 0.9038 but widened the intervals by a factor of 1.67 (mean width 48.45 to 80.82~W/m$^2$); the decision rules were evaluated at 90\% only.
	
	\begin{table}[H]
		\caption{Aggregate generator scheduling results over the twelve sites (90\% intervals, illustrative assumptions).\label{tab:microgrid}}
		\begin{tabularx}{\textwidth}{lccc}
			\toprule
			\textbf{Measure} & \textbf{Deterministic} & \textbf{Split CP} & \textbf{ACI}\\
			\midrule
			Generator activation hours  & 66,954 & 68,496 & 68,694\\
			Missed shortfalls &    503 &    162 &    140\\
			\bottomrule
		\end{tabularx}
	\end{table}
	
	\section{Discussion}\label{sec:4.0}
	
	\subsection{General Discussion}\label{sec:4.1}
	\subsubsection{Point Forecast Accuracy}
	The tuned CNN--LSTM forecast one-hour-ahead GHI with a daytime MAE of 21.39~W/m$^2$, MAPE of about 8\% (skill score 0.728 relative to the seasonal naive benchmark), little variation across runs (coefficient of variation 0.65\% over three runs) and a site-level MAE of 19.54--22.95~W/m$^2$. Tuning reduced its MAE by 8.0\% at all sites, so the weaker performance of the untuned hybrid was due to configuration rather than architecture; as expected from previous work on hybrid CNN--LSTM models improving on standalone LSTMs \cite{ghimire2019deep}, the tuned hybrid’s MAE was 10.7\% lower than standalone LSTM but loss significantly lower at all twelve sites. The standalone CNN had the highest error rate among the trained models, supporting the idea that convolutional layers can learn local patterns but not temporal dependencies.
	
	The hybrid did not, however, beat XGBoost, which had lower error across all pooled metrics (MAE was 1.5\% lower). In the primary daytime absolute-error Diebold--Mariano comparison, XGBoost had significantly lower loss at two of twelve sites after Holm adjustment, but tuned CNN--LSTM was not significantly better at any site; no significant differences were found after Holm adjustment for squared-error comparisons. These results show that in general the gap between the top models was small and varied across periods and loss functions. This is consistent with studies where tree-based ensembles were more accurate than linear models and simple neural networks at short horizons \citep{yagli2019automatic,ledmaoui2023forecasting} and \citet{fundama2026forecasting}, which found XGBoost competitive with the best model and differences between leading models small under Diebold--Mariano testing. Three results can be presented to explain why the two models were so close. First, over a 1-hour horizon, GHI is strongly autocorrelated (0.943 at lag 1). Elastic Net explained most of the variance ($R^2=0.984$) with its largest coefficients on current GHI and first lag so a deep model has little additional structure to learn; second, the spatial lag of GHI contributed 0.7489 of XGBoost importance, so engineered spatial features gave the tree model much of the cross-site information that convolutional layers were designed to learn; third, only CNN--LSTM was tuned, so a tuned XGBoost might have been even better, but the result is not a firm ranking, as we did not perform spatial feature ablation. As no spatial feature ablation was performed, these two points are possible causes but not proven. Clear-sky GHI was not included as input, and CSI and spatial-lag importance were both below 0.01, so unrealistically informative predictors did not drive XGBoost’s accuracy. The largest difference between the two models was in sMAPE (25.5\%): unlike MAPE, this is a measure of hours below 10~W/m$^2$ and excludes sunrise and sunset, so CNN--LSTM errors are larger near sunrise and sunset, even though errors were not stratified by irradiance level.
	
	The seasonal naive model had a much smaller MAE than persistence, but the RMSE was similar: repeating the previous hour is heavily penalised (the ramp-up in the morning and evening is steep); repeating the previous day reproduces the diurnal profile but makes large errors when cloud conditions change between days. The problem was not with any one model; it was with the local GHI series, because Phalaborwa was the hardest site for five of the six models trained and also had the most widely spaced ACI intervals and the lowest Split CP coverage.
	
	\subsubsection{Reliability of the Conformal Prediction Intervals}
	For the 2024 test set, empirical pooled coverage of Split CP at nominal levels 90\% and 95\% is 0.9006 and 0.9501, respectively. Though these values are near the target values, they should be interpreted as observed test-set coverage, not as evidence that a standard finite-sample marginal guarantee was met in this experiment. The calibration period was also used for model selection (see Section~\ref{sec:2.5}), so there might be temporal and spatial dependence which can violate exchangeability. The similar calibration and test score means (11.21 and 11.22~W/m$^2$) do not establish exchangeability. These results extend recent applications of conformal prediction to wind and solar forecasting \citep{nthangeni2026enhancing, Nam2025comparativeAO, Moradi2025EnhancedRE} by providing an empirical assessment for hourly GHI across a network of rural sites. Pooled coverage masked the large difference between day and night (Table~\ref{tab:daytime_coverage}). Night hours (48.1\% of test forecasts) have zero GHI so are always covered but daytime at 90\% level was only 0.8084 for Split CP and 0.8050 for ACI; coverage varied by site (Split CP all-hour PICP at 90\%: Phalaborwa 0.8886 -- Burgersfort 0.9142); over time too: in non-overlapping seven-day windows 46.2--55.8\% of windows per site were below 90\%. Quantile for each site separately reduced the all-hour range to 0.8962--0.9076 but not the daytime range to 0.7996--0.8215.
	
	Calibrating day and night regimes separately made the coverage in the forecast-defined day regime close to nominal: 0.9014 (Split CP) and 0.8980 (ACI) at the 90\% level, and 0.9496 and 0.9489 at the 95\% level (Table~\ref{tab:daynight}). The price was wider in day-regime intervals (mean width about 93--95~W/m$^2$ at 90\% compared with 63--68~W/m$^2$ over daytime hours with pooled calibration). The day regime covered 55.8\% of test hours, while observed GHI > 0 covered 51.9\%. The day/night-aware regime should not be taken as nominal coverage for all hours with positive observed GHI, as it is defined based on forecast GHI.
	
	The guarantee for conventional split CP is marginal relative to its assumptions and does not imply coverage of site, time window, or operating regime. Site-level and weekly variation observed in this study further highlights that more than just aggregate test coverage should be considered when characterising interval reliability. The 46.2–55.8\% of seven-day windows per site with coverage below 90\% indicates some temporal variation in the empirical performance. Results are not strong enough to conclude that exchangeability is approximately satisfied or that a formal guarantee holds for the test period, because hourly errors are correlated. The 2023 period is used for both model selection and calibration.
	
	There was no clear improvement with either conformal method. ACI’s pooled and daytime empirical coverage was within 0.5 percentage points of Split CP’s. However, its 90\% interval score was 8.2\% lower than Split CP’s (10.8\% lower at 95\%), so adaptive intervals used their width more efficiently according to this score. ACI is not reacting to covariates such as cloud cover, but to the recent history of coverage error, so it can respond to a prolonged period of higher coverage error without anticipating a change in conditions. ACI is therefore a good adaptive comparator, while Split CP is a less complex fixed-quantile comparator. What was particularly interesting was that forecast day-regime coverage approached nominal coverage due to regime-specific calibration rather than time-specific adaptation; most deficits in both scoring were simply differences between day/night scores.
	
	\subsubsection{Operational Implications}
	For the illustrative scheduling analysis, interval-based rules had 2.3--2.6\% more activation hours for generators and 67.8--72.2\% fewer missed shortfalls. ACI reduced missed shortfalls by 22 hours compared to Split CP, but at the cost of 198 additional activation hours. This is what we would expect from microgrid literature, where forecast errors cause unplanned deficits \cite{osifeko2025scenario} and inefficient backup scheduling \cite{Jain2025IntelligentEM}: the intervals allow an operator to trade additional hours during which generator activation is indicated against the risk of residual shortfall (a point forecast cannot do that). Note that the simulation does not model physical start/stop cycles or generator operating constraints, so counts should not be taken as actual engine start-ups nor as a direct measure of start-up costs. The analysis shows not a cost saving, but the direction of the trade-off between extra activation hours and the price of fuel, the cost of unserved energy, and equipment constraints not modelled. The battery-reserve analysis also showed another practical difference: the split CP reserve was virtually fixed (16.24~W/m$^2$). ACI reserve expanded with larger errors of refuel, cost of unserved energy and equipment constraints that are cent history and contracted with smaller errors. The 95\% intervals, being 1.67 times wider, would call for larger reserves.
	
	\subsubsection{Spatial and Seasonal Structure}
	Pairwise Kendall’s $\tau$ between sites (0.7082--0.8906) decreased with distance (as expected if the twelve sites share atmospheric processes). \cite{sigauke2023spatio} used Kendall’s $\tau$ to describe associations between radiometric stations in South Africa and Namibia, and here the values are high relative to the 0.35 threshold they used for a strong association (their stations were sparser, and the present data come from a gridded product). Moran’s $I$ for site-level mean GHI was positive but small (0.1565), so hourly co-movement was much stronger than clustering of mean levels (the narrow range of site means and west--east decline in mean GHI explain why). Spatial lag of GHI was among the largest Elastic Net coefficients and the most important XGBoost feature 
	\cite{blanc2017short, sigauke2023spatio}, implying that information from neighbouring sites is useful for single-site forecasting, although no controlled test was conducted. The Mann--Kendall test did not find a monotonic trend in annual mean daytime GHI over 2015 -- 2024 ($p=0.2831$). This is not that the underlying distributions were the same or that there was no temporal shift between the training, calibration, and test periods, but rather that no monotonic trend was found in that annual summary.
	
	\subsubsection{Unanticipated Findings}
	There were a few surprises. The Elastic Net kept all 31 features: cross-validated error was the same for every mixing value, and the selected penalty lay near the bottom of the grid, so little shrinkage was needed at this sample size (although a finer grid would be required to confirm the optimum). Extreme values flagged did not improve accuracy (XGBoost MAE +0.21$\%$); so their presence was justified as real variability in the atmosphere. A 72 h look-back had about 3$\%$ lower validation loss than the 24 h window used for all models, so a larger window could slightly decrease errors; lastly, the selected dropout rate and learning rate were at the bottom of the search range, so the best may lie outside that range.
	
	\subsection{Limitations of the Study} \label{sec:4.2}
	\textbf{Data source and temporal availability}. NASA POWER data are reanalysis estimates, not ground measurements; accuracy values refer to consistency with the reanalysis series, and uncertainty associated with an individual reanalysis series was not propagated. Two site pairs had one or more matching cells in the $1^\circ\times1^\circ$ solar grid, and high inter-site correlations are in part a result of the smoothness of the gridded product (series are different but not statistically independent). Hourly data were retrieved using Local Solar Time (LST). The 12 sites are all within a 15-degree longitude band around 30$^\circ$E, so the LST convention ensures a consistent hourly reference throughout the study network, rather than a one-hour offset between subsets of the sites. NASA POWER reports typical archive latency for meteorological parameters 2--3 days and for solar parameters 5--7 days \cite{NASA_POWER_Data_FAQ}. The experiments should therefore be seen more as a retrospective forecasting evaluation based on historical data than as proof that the same POWER feed can deliver real-time inputs to an operating microgrid. An operational data source with low latency would be required in a deployed real-time system or other data acquisition mechanism.
	
	\textbf{Evaluation design}. Only one chronological split (one calibration year and one test year) was used at a one-hour horizon, so coverage and the small gap between the two leading models in other years may be different; microgrid scheduling typically requires longer horizons. Data from 2023 were reused for conformal calibration, selection of the best training run, early stopping and hyperparameter optimisation. This reuse means that the fitted model was not chosen independently of the calibration observations. Hence, the standard split-conformal finite-sample marginal coverage guarantee does not hold in the reported experiment: that guarantee would require a separate calibration period (not used for model selection) or a nested/rolling-origin design to measure it directly.
	
	\textbf{Model comparison and error analysis}. Only CNN--LSTM was tuned; cross-validated grid search for the tree models was computationally not feasible. There is no distinction between DM tests for dependence of neighbouring sites, nor error distribution with respect to sky condition (so explanations for differences between models are not controlled tests).
	
	\textbf{Uncertainty quantification}. The empirical coverage results should not be interpreted as a formal finite-sample guarantee. Standard split CP assumes exchangeability between calibration and test examples and the prediction model does not depend on the calibration examples (which is problematic because 2023 is reused for model selection and calibration); hourly observations are serially dependent, and observations are location dependent so exchangeability is difficult; this single year test is thus empirical rather than a formal verification of guaranteed coverage. Nonconformity scores are unnormalised absolute errors, so interval width does not vary with covariates. Day/night regimes were defined from the forecast, so variants’ coverage over hours with observed GHI > 0 was not reported, nor were intervals compared with other uncertainty quantification methods. ACI is considered an adaptive sequential method, and its empirical results do not provide conditional coverage at each site or eliminate temporal and spatial dependence.
	
	\textbf{Operational analysis and scope}. The microgrid analysis did not simulate generator on/off transitions, individual physical start events, minimum run times, start-up delays, load profiles, battery dynamics, fuel costs, or tariff costs; instead, it assumed these parameters and calculated hourly generator activation decisions based on rules. Activation-hour results, therefore, are not a representation of generator cycling or of actual operating cost but rather a decision-rule trade-off. Analysis was done only at the 90\% level. The study includes 12 sites within a single province (not deployed in an operating microgrid).
	
	\section{Conclusions}\label{sec:5.0}
	
	The current work proposed and validated a GHI forecasting model that accounts for uncertainties, using a spatio-temporal CNN-LSTM model in conjunction with split conformal prediction and ACI, trained on hourly NASA POWER data collected between 2015 and 2024 at 12 rural sites in Limpopo Province. The related microgrid case was a representative decision analysis using assumed PV and generator parameters; it was not a representation of an existing microgrid nor a techno-economic analysis. The tuned CNN--LSTM achieved a daytime MAE of 21.39~W/m$^2$ and was significantly more accurate than the naive, Random Forest, and standalone deep learning benchmarks. However, it was not more accurate than XGBoost, whose 1.5\% lower MAE was significant at only two of twelve sites. On the 2024 test set, the conformal methods achieved near-nominal empirical pooled coverage (Split CP 0.9006 and 0.9501; ACI 0.8989 and 0.9494 at the 90\% and 95\% levels). However, daytime coverage at the 90\% level was approximately 0.81, and a separate day/night calibration procedure resulted in coverage near nominal in the day regime as defined in the forecast. These are not the results of the typical split-conformal finite-sample coverage guarantee, as the 2023 observations were used for both model choice and calibration. The exchangeability assumption is also complicated by temporal and spatial dependence. ACI yielded time-varying intervals with lower interval scores but not higher pooled or daytime empirical coverage. The illustrative rule-based analysis showed that scheduling at the lower bound of the interval could reduce the number of missed shortfall hours by 67.8--72.2\% while increasing the number of hourly generator activation decisions by 2.3--2.6\%.
	
	Three findings lie outside this data. First, a well-tuned hybrid deep model can match gradient boosting, albeit not exceed it, on a 1-hour horizon, and so should be compared to robust tree models. Second, 'near-nominal' aggregate empirical coverage may reveal undercoverage during both day and night; it should be calibrated separately, with intervals that provide guidance for daytime decisions. Third, the illustrative decision analysis suggests that prediction intervals will reveal a trade-off between hourly decisions to activate generators and shortfall risk and suggest that the level of the interval should be commensurate with the operator's level of risk tolerance: the 95\% intervals were found to be 1.67 times wider than the 90\% intervals and hence required larger reserves.
	
	Future work can be divided into the following tasks: testing the models under the same tuning budgets, ablating spatial features, stratifying errors by sky conditions, adding a spatio-temporal Gaussian process benchmark \citep{sigauke2023spatio}, extending the models to longer horizons with a rolling-origin evaluation, and testing the decision rules in a techno-economic microgrid simulation incorporating load, generator, battery, and cost models.
	
	\vspace{6pt} 
	
	\subsection*{Funding}
	This research was funded by the DST-CSIR National e-Science Postgraduate Teaching and Training Platform (NEPTTP): \url{http://www.escience.ac.za/} (accessed on 1 January 2025).
	
	\subsection*{Data availability}
	The hourly data were obtained from the NASA Prediction of Worldwide Energy Resources (POWER) project through the POWER hourly point API \url{https://power.larc.nasa.gov/api/temporal/hourly/point} (accessed on 24 August 2026).
	
	\subsection*{Acknowledgments}
	The authors gratefully thank the support given to this research by the DST-CSIR National e-Science Postgraduate Teaching and Training Platform (NEPTTP). Any opinions, findings, conclusions or recommendations presented in this material are those of the authors and do not necessarily reflect the views of NEPTTP. 
	
	\subsection*{Conflict of interest}
	In this manuscript, the~authors stated that there are no conflicts of interest. The~funding bodies were not involved in the design of the study, data collection, analysis, interpretation, manuscript writing, or ~the decision to publish~findings.
	
	\section*{Abbreviations}{
		The following abbreviations are used in this manuscript:
		\\
		
		\noindent
		\begin{tabular}{@{}ll}
			ACI & Adaptive Conformal Inference\\
			CNN & Convolutional Neural Network\\
			CP & Conformal Prediction\\
			CRPS & Continuous Ranked Probability Score\\
			CSI & Clear-Sky Index\\
			DM & Diebold--Mariano\\
			GHI & Global Horizontal Irradiance\\
			GPD & Generalised Pareto Distribution\\
			LSTM & Long Short-Term Memory\\
			MAE & Mean Absolute Error\\
			MAPE & Mean Absolute Percentage Error\\
			MERRA-2 & Modern-Era Retrospective Analysis for Research and Applications, Version 2\\
			NASA POWER & NASA Prediction of Worldwide Energy Resources\\
			PICP & Prediction Interval Coverage Probability\\
			PINAW & Prediction Interval Normalised Average Width\\
			POT & Peaks-Over-Threshold\\
			PV & Photovoltaic\\
			RF & Random Forest\\
			RMSE & Root Mean Squared Error\\
			sMAPE & Symmetric Mean Absolute Percentage Error\\
			XGBoost & Extreme Gradient Boosting
		\end{tabular}
	}
	

\end{document}